\documentclass{aa}
\usepackage{graphicx}
\usepackage{txfonts}
\usepackage{natbib}
\usepackage{xcolor}
\usepackage{booktabs}
\usepackage{url}
\usepackage{amsmath}
\bibpunct{(}{)}{;}{a}{}{,}
\usepackage{hyperref}
\hypersetup{pdfencoding=auto,colorlinks=true,citecolor=blue!60!black,linkcolor=blue!60!black,urlcolor=blue!60!black,
  pdftitle={}, pdfauthor={}, pdfsubject={}, pdfkeywords={}, pdfcreator={}, pdfproducer={}}
\pdftrailerid{}
\newcommand{\hmpc}{h^{-1}\,\mathrm{Mpc}}
\newcommand{\kms}{\mathrm{km\,s^{-1}}}
\newcommand{\Reff}{R_{\rm eff}}
\newcommand{\Dth}{\Delta_{\rm th}}

\AtBeginDocument{\nolinenumbers\let\linenumbers\relax}
\begin{document}

\title{Stretched by the cosmic tides: oriented CMB lensing of cosmic voids from BOSS to DESI quasars}
\author{Mart\'{\i}n G. Richarte\inst{1,2}\thanks{\email{martin@df.uba.ar}} \and Diego G. Lambas\inst{3,4}\thanks{\email{diego.garcia.lambas@unc.edu.ar}}}
\institute{Departamento de F\'{\i}sica, Facultad de Ciencias Exactas y Naturales, Universidad de Buenos Aires, Buenos Aires, Argentina
\and Centro de Ci\^encias Naturais e Humanas, Universidade Federal do ABC, Santo Andr\'e, SP, Brazil
\and Instituto de Astronom\'{\i}a Te\'orica y Experimental (IATE), CONICET-UNC, C\'ordoba, Argentina
\and Observatorio Astron\'omico de C\'ordoba (OAC), UNC, C\'ordoba, Argentina}
\date{}
\titlerunning{Oriented CMB lensing of cosmic voids}
\authorrunning{M. G. Richarte and D. G. Lambas}

\abstract
{We study the anisotropy of the mass distribution around cosmic voids with the CMB lensing convergence maps of Planck PR4 and ACT DR6. The lensing convergence of voids is usually averaged in circular annuli, which removes any anisotropy. Here, we orient each void by the axis of least compression of the projected tidal field of the surrounding galaxies before stacking. We identify voids with a spherical void finder in BOSS DR12 galaxies at $0.15<z<0.60$ and in DESI DR1 quasars at $1<z<2$, measure the tidal field with the BOSS galaxies and with the DESI emission-line galaxies and quasars, and compare the convergence quadrupole with $\Lambda$CDM templates built in the same way from the AbacusSummit light cones. For 9\,826 BOSS voids we find the PR4 quadrupole at $3.8\sigma$, with an amplitude relative to the template of $A=0.81\pm0.19$. For 10\,384 quasar voids we find it at $4.9\sigma$ with PR4, once the tidal field is measured relative to the DR1 random catalogs, and PR4 and ACT together give $A=0.79\pm0.14$, a $5.6\sigma$ detection. In both samples the signal originates in the walls at 1.5--2.5 void radii; we test that the $45^\circ$ component is null and that no stacking realization with shuffled orientations reaches this amplitude. Quasar voids with the strongest tides give $A=1.10\pm0.24$, against $0.54\pm0.22$ for the weakest tides. In the simulations, we find that the most massive clusters around a void lie at the ends of its axis of least compression. Thus, matter outflows faster in the perpendicular direction to the void major axis. Our results show how the mass around voids organizes along the tidal field principal axes in the redshift range $z=0.15$ to $z=2$ and with amplitudes in general agreement with the $\Lambda$CDM predictions.}


\maketitle
\nolinenumbers

\section{Introduction}\label{sec:intro}

Voids are the largest underdense regions of the cosmic web \citep{Bond1996}. They grow from negative density fluctuations and expand faster than the background, while the tidal field of the surrounding structure compresses them along one direction and stretches them along another \citep{Icke1984,Sheth2004,Shandarin2006,Platen2008}. The walls and filaments that bound a void are therefore not distributed uniformly around it, since matter leaves the void along the direction of least compression and accumulates in the structures at its ends.

The CMB lensing convergence integrates the matter along the line of sight, so it can provide measures of the mass around voids independent of the particular tracer bias associated with the identification of these structures. On the observational side, a void-stacked convergence, negative at the center of the voids and positive at their walls, has been measured for voids in BOSS galaxies, DES and photometric samples \citep{Cai2017,Raghunathan2020,Vielzeuf2021}, for voids traced by rich clusters \citep{Toscano2026}, and, at $z>1$, for voids traced by DESI quasars, detected at $7.5\sigma$ \citep[][hereafter paper~I]{Richarte2026}. All these measurements average the convergence in circular annuli, which removes any anisotropy of the mass around the voids. If each void is first rotated onto a direction defined by its environment, the stacking acquires a quadrupole that measures how the mass in the walls and filaments is distributed with respect to that direction.

Voids can also be used as an important cosmological probe. Their abundance, density profiles and the void-galaxy correlation function, and redshift-space distortions around them may give useful constraints on the growth of structure and the expansion history \citep{Sutter2014,Hamaus2016,Hamaus2022}, and their shapes respond to the dark energy and to the tidal field in which they evolve \citep{LavauxWandelt2012,Bos2012}. \citet{Platen2008} found in simulations that the shapes of voids are aligned with each other and with the large-scale tidal field, as expected from the anisotropic collapse of the surrounding matter. These alignments have so far been studied with the positions of galaxies, whose relation to the mass depends on the bias of the tracers. However, lensing measures the total mass distribution, so it can test directly the way all the matter, and not only the galaxies, is organized by the tidal field around voids. In DESI DR1, \citet{Monllor2026} identified voids in the bright galaxies at $0.1<z<0.3$ and in the luminous red galaxies at $0.4<z<0.8$, with similar ellipticities in both samples and the mass depletion expected as voids evolve. Their analysis uses the galaxies alone. In this work we use CMB lensing to measure the mass around voids oriented by the tidal field, in BOSS galaxies and in DESI quasars up to $z=2$.

This work belongs to a program on the large-scale structure traced by rare objects. We showed that quasar pairs trace the large-scale structure \citep{Richarte2025}, that physical quasar pairs in DESI DR1 mark protoclusters at $z\approx2$ \citep{RicharteLambas2026b}, and that the baryon acoustic oscillations can be measured with the all-sky Wen \& Han cluster catalog combined with the 2MASS Redshift Survey \citep{RicharteLambas2026a}. In paper~I \citep{Richarte2026} we identified voids in the DESI DR1 quasars at $1<z<2$ and detected their CMB lensing. Here we turn to the orientation of these and of lower-redshift voids.

By means of oriented stacks, \citet{Lokken2022} found an anisotropic thermal Sunyaev--Zel'dovich signal around galaxy clusters, aligned with their supercluster environment, and \citet{Fang2026} studied the effect of the orientation relative to the line of sight on voids identified in weak-lensing maps. Recently, \citet{LeeHadzhiyska2026} used the tidal field of DESI galaxies to orient CMB lensing cutouts around the galaxies themselves. A spherical void finder assigns no axis to a void, and with sparse tracers the shapes of individual voids are dominated by shot noise. The tidal field of the surrounding galaxies, however, defines an axis for every void, and it can be measured with the same galaxy catalogs.

In this paper we focus on the orientation of voids identified with a spherical void finder by the projected tidal field of the surrounding galaxies, and we measure the quadrupole of the Planck PR4 and ACT DR6 convergence around them, in BOSS DR12 at $0.15<z<0.60$ and in DESI DR1 quasars at $1<z<2$. We compare the measurements with $\Lambda$CDM templates built from the AbacusSummit light cones, with the same finder, orientation, and filters, and with the Born convergence of all the matter. We then use the simulations to identify the structures traced by the tidal axis around a void. This paper is organized as follows. In Sect.~\ref{sec:data} we describe the data and the simulations, and in Sect.~\ref{sec:method} the method. We present the results in Sect.~\ref{sec:results} and analyze the simulations in Sect.~\ref{sec:sims}. We discuss the results in Sect.~\ref{sec:discussion} and summarize our conclusions in Sect.~\ref{sec:conclusions}.

Throughout, we adopt the flat $\Lambda$CDM cosmology of the AbacusSummit base simulations, with $\Omega_{\rm m}=0.3152$, $h=0.6736$ and one massive neutrino of 0.06\,eV. Distances are comoving and are quoted in $\hmpc$, and halo masses in $h^{-1}M_\odot$.

\section{Data and simulations}\label{sec:data}

\subsection{Galaxies, quasars and voids}\label{sec:samples}

We use the combined CMASS and LOWZ large-scale structure catalogs of BOSS DR12 \citep{Reid2016,Alam2017} in both Galactic caps, with the systematic, close-pair and redshift-failure weights, and the quasars of the DESI DR1 large-scale structure catalogs, version 1.5 \citep{DESI2022,Ross2025,DESI2025}, selected as in \citet{Chaussidon2023}. At $1<z<2$, the DR1 sample contains 706\,723 quasars over an observed area of 7198\,deg$^2$. The tidal field of the quasar voids is measured with the DR1 emission-line galaxies (ELGs, sample \texttt{ELG\_LOPnotqso}) and quasars together, and that of the BOSS voids with the BOSS galaxies.

Voids are identified with the Sparkling finder \citep{Padilla2005,Ruiz2015,Ruiz2019}, which finds the largest spheres with integrated density contrast below $\Dth=-0.7$,
\begin{equation}\label{eq:sparkR}
N(<R)<(1+\Dth)\,\frac{4\pi}{3}\,n_0R^3,
\end{equation}
where $N(<R)$ is the number of tracers inside the sphere of radius $R$ and $n_0$ is the mean tracer density, then recenters them, removes overlaps in favor of the larger sphere, and drops voids that are not complete inside the survey. The sphere fixes only the center and the radius of the void, not the distribution of the mass around it, which is the subject of this paper. The radius of a Sparkling void is its effective radius, $\Reff=R$; for a void of arbitrary shape and volume $V$ we use $\Reff=(3V/4\pi)^{1/3}$. Before the voids are found, each tracer is kept with probability $n_0/n(z)$, where $n(z)$ is the mean tracer density at redshift $z$, so that the radial selection is removed, and the masked regions and the volume outside the survey are filled with a Poisson buffer of the same density. For BOSS we use $n_0=1.5\times10^{-4}\,h^3$Mpc$^{-3}$, seeds on a grid of $6\hmpc$ and a minimum radius of $12.2\hmpc$, which give 4\,517 voids at $0.15<z<0.43$ and 6\,913 at $0.43<z<0.60$, with a median radius of $19.6\hmpc$. The quasar voids are the 16\,557 voids of paper~I, found at $n_0=2\times10^{-5}\,h^3$Mpc$^{-3}$ with a minimum radius of $24\hmpc$, with a median radius of $40.5\hmpc$. Table~\ref{tab:samples} summarizes the samples.

\begin{table}
\caption{Void samples. $n_0$ is the density of the void tracers, $R_{\min}$ the minimum and ${\rm med}(\Reff)$ the median void radius, $N_{\rm v}$ the number of voids, $N_{\rm tid}$ the number that pass the coverage cut of the tidal map, and $N_{\rm PR4}$ and $N_{\rm ACT}$ those that also pass the lensing masks.}
\label{tab:samples}
\centering\footnotesize\setlength{\tabcolsep}{3pt}
\begin{tabular}{lcc}
\toprule
 & BOSS DR12 & DESI DR1 quasars \\
\midrule
Redshift & $0.15<z<0.60$ & $1<z<2$ \\
Tidal tracers & BOSS galaxies & ELGs + quasars \\
$n_0$ [$h^3$Mpc$^{-3}$] & $1.5\times10^{-4}$ & $2\times10^{-5}$ \\
$R_{\min}$, ${\rm med}(\Reff)$ [$\hmpc$] & 12.2, 19.6 & 24, 40.5 \\
$N_{\rm v}$ & 11\,430 & 16\,557 \\
$N_{\rm tid}$ & 10\,623 & 11\,694 \\
$N_{\rm PR4}$, $N_{\rm ACT}$ & 9\,826, 2\,636 & 10\,384, 3\,873 \\
\bottomrule
\end{tabular}
\end{table}

\subsection{CMB lensing maps}\label{sec:maps}

We use the minimum-variance Planck PR4 lensing reconstruction \citep{Carron2022}, with the mean field subtracted, and the ACT DR6 baseline reconstruction \citep{Madhavacheril2024,Qu2024}. Both are Wiener filtered,
\begin{equation}\label{eq:wiener}
\kappa^{\rm WF}_{LM}=\frac{C_L^{\kappa\kappa}}{C_L^{\kappa\kappa}+N_L^{\kappa\kappa}}\,\kappa_{LM},
\end{equation}
where $\kappa_{LM}$ are the harmonic coefficients of the convergence at multipole $L$, $C_L^{\kappa\kappa}$ its power spectrum and $N_L^{\kappa\kappa}$ the reconstruction noise, for $8\le L\le2048$ (PR4) and $8\le L\le1535$ (ACT), and synthesized as HEALPix \citep{Gorski2005} maps at $N_{\rm side}=2048$ and 512. We keep the pixels where the PR4 mask exceeds 0.9 (a sky fraction $f_{\rm sky}=0.670$) and where the apodized ACT mask is at least 0.99 ($f_{\rm sky}=0.213$).

\subsection{Simulations}\label{sec:abacus}

The $\Lambda$CDM expectation comes from the AbacusSummit base simulations \citep{Maksimova2021}, a $2\,h^{-1}$Gpc box with $6912^3$ particles in the fiducial cosmology. We use the halo light cone of the CompaSO halos \citep{Hadzhiyska2022CompaSO,Hadzhiyska2022} and the Born convergence maps of all the particles of the AbacusLensing light cones \citep{Hadzhiyska2023} to build the templates (Appendix~\ref{app:templates}), and a snapshot at $z=0.2$, with halos and a 3\% subsample of the particles, to interpret the signal (Sect.~\ref{sec:sims}).

\section{Oriented stacks}\label{sec:method}

\subsection{Convergence of an oriented void}\label{sec:cartoon}

\begin{figure*}[t]
\centering
\includegraphics[width=0.92\textwidth]{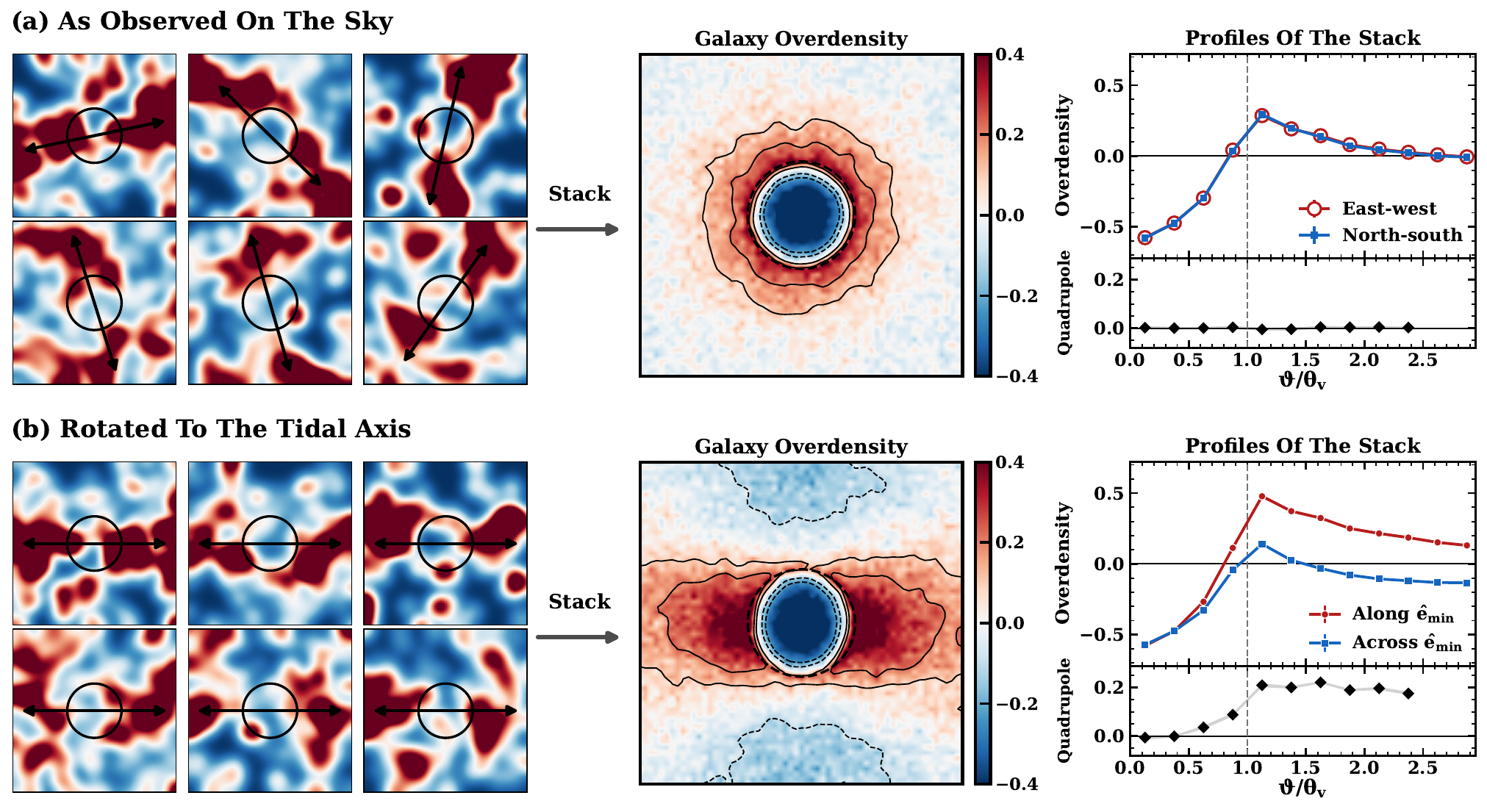}
\caption{Effect of the orientation on a stack of voids, with the BOSS galaxies. Left: projected galaxy overdensity around six BOSS voids with strong tides, smoothed with a Gaussian of $0.3\,\theta_v$, with $\theta_v$ the angular radius of the void (circle); the arrows are the axes of least compression of the tidal field (Sect.~\ref{sec:tidal}). Center: stack of 9\,327 voids, with contours of the galaxy overdensity at $\pm0.1$ and $\pm0.2$; the dashed circle is $\theta_v$. Right: overdensity of the stack against the angular distance $\vartheta$ to the center, within $30^\circ$ of the horizontal (red) and the vertical (blue) direction, and its quadrupole, the mean of the overdensity times $2\cos2\phi$ in rings, with $\phi$ measured from the horizontal; the jackknife errors are mostly smaller than the points. (a) Voids as observed, with north up: the axes point in all directions, the two profiles agree and the quadrupole cancels. (b) The same voids rotated so that the axis is horizontal: the wall is higher along the axis, 0.48 against 0.14 at $1.1\,\theta_v$. The galaxies within $\pm\Reff$ of each void along the line of sight are used, divided by the DR12 randoms. Since the same galaxies define the axis, (b) illustrates the method and is not an independent detection.}
\label{fig:cartoon}
\end{figure*}

The CMB lensing convergence in the direction $\hat{\boldsymbol n}$ is the projected density contrast \citep{Lewis2006},
\begin{equation}\label{eq:kappa}
\kappa(\hat{\boldsymbol n})=\int_0^{\chi_*}d\chi\,W(\chi)\,\delta(\chi\hat{\boldsymbol n},\chi),
\end{equation}
with the lensing kernel
\begin{equation}\label{eq:W}
W(\chi)=\frac{3H_0^2\Omega_{\rm m}}{2c^2}\,\chi\,[1+z(\chi)]\,\frac{\chi_*-\chi}{\chi_*},
\end{equation}
where $\delta$ is the matter density contrast, $H_0$ the Hubble constant, $c$ the speed of light, $\chi$ the comoving distance and $\chi_*$ the distance to the last-scattering surface. A void at distance $\chi_v$, much larger than its size, acts as a thin lens, $\kappa(\boldsymbol\theta)=W(\chi_v)\int\delta\,d\chi_\parallel$, where $\boldsymbol\theta$ is the angular position with respect to the void center and $\chi_\parallel$ is the coordinate along the line of sight. For a uniform underdensity $\delta_v<0$ bounded by an ellipsoid, $\kappa$ is $W(\chi_v)\delta_v$ times the length of the line of sight inside the void. Three properties follow. First, the integral of $\kappa$ over the sky, $W(\chi_v)\delta_vV/\chi_v^2$ for a void of volume $V$, does not depend on the shape or the orientation, and it measures the mass deficit. Second, the central convergence is deeper when the long axis of the void lies along the line of sight. Third, the isocontours of $\kappa$ are ellipses with the projected axis ratio $q_\perp$ of the void. For a profile with elliptical isocontours, $\kappa(R,\phi)=\mathcal K(\tilde R)$, with $R$ the projected distance from the center, $\phi$ the position angle from the projected major axis, $\mathcal K$ the profile of the equivalent circular void, and the elliptical radius $\tilde R\simeq R(1-\eta\cos2\phi)$ to first order in the projected ellipticity $\eta=(1-q_\perp)/(1+q_\perp)$. A Taylor expansion gives
\begin{equation}\label{eq:k2model}
\kappa(R,\phi)\simeq\kappa_0(R)+\kappa_2(R)\cos2\phi,\qquad\kappa_2(R)=-\eta\,R\,\frac{d\kappa_0}{dR}.
\end{equation}
Inside the void, $d\kappa_0/dR>0$, so $\kappa_2<0$: the deficit extends further along the major axis. Outside the compensation ridge, where $\kappa_0$ decreases toward zero, $\kappa_2>0$: the wall carries more mass along the axis than across it. The quadrupole of an oriented stack thus measures how the mass deficit inside the void and the mass excess in its walls are distributed with respect to the chosen direction. Figure~\ref{fig:cartoon} shows this with the BOSS galaxies. The voids stacked as they are on the sky give a round void with a round wall, and the same voids rotated to a common axis, defined in Sect.~\ref{sec:tidal}, give a wall concentrated along that axis.

\subsection{Tidal orientation}\label{sec:tidal}

\begin{figure*}[t]
\centering
\includegraphics[width=1.0\textwidth]{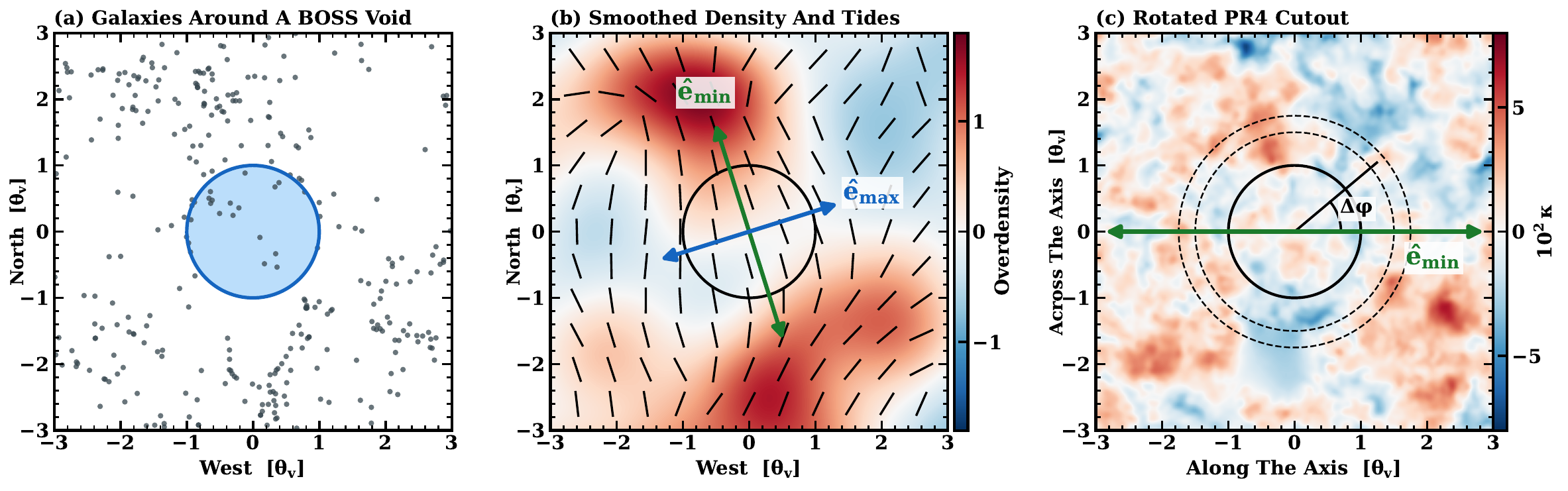}
\caption{Orientation of a void by the tidal field, for a BOSS void at $z=0.418$ with $\Reff=28.9\hmpc$ and $\theta_v=1.47^\circ$ (circle), one of the six of Fig.~\ref{fig:cartoon}. (a) BOSS galaxies of its redshift shell. (b) Overdensity of the shell smoothed with $\sigma_{\rm tid}$ (color) and axis of least compression of the projected tidal tensor at each point (segments); at the void the axis $\hat{\boldsymbol e}_{\min}$ (green) has $\psi_{\rm tid}=17^\circ$ and points to the overdensities on both sides, and $\hat{\boldsymbol e}_{\max}$ (blue) is perpendicular to it. (c) PR4 convergence around the same void, rotated so that $\hat{\boldsymbol e}_{\min}$ is horizontal and scaled by $\theta_v$; $\Delta\phi$ is the angle from the axis, and the dashed circles limit one of the ten rings of Sect.~\ref{sec:rings}. The map of a single void is dominated by noise, so thousands are stacked.}
\label{fig:tidalcartoon}
\end{figure*}

Following \citet{LeeHadzhiyska2026}, we orient each void by the projected tidal field of the tracers in a redshift shell around it (Fig.~\ref{fig:tidalcartoon}). Shells of comoving width $L_{\rm sh}=2\,{\rm med}(\Reff)$, twice the median radius of the voids ($39.2\hmpc$ for BOSS and $81.1\hmpc$ for the quasars), are centered every $L_{\rm sh}/2$, and each void is assigned to the shell whose center is closest to it. In each shell the tracers are counted in HEALPix pixels $p$ at resolution parameter $N_{\rm side}=512$ (pixel side $0.11^\circ$), with their weights $w_t$, and the projected overdensity is
\begin{equation}\label{eq:delta}
\delta_p=\frac{\sum_{t\in p}w_t}{\bar n\,f_p}-1,
\end{equation}
where $\bar n$ is the mean weighted count per unit of covered area and $f_p$ is the angular completeness of the pixel. For BOSS, $f_p$ is the completeness map. The completeness of DR1 changes across the footprint with the number of observed passes, so for the DESI tracers we replace $\bar nf_p$ by the weighted counts of the clustering randoms, $R_{t,p}$, separately for each tracer $t$,
\begin{equation}\label{eq:deltaran}
\delta_p=\frac{\sum_t\left(N_{t,p}-\alpha_tR_{t,p}\right)}{\left\langle\sum_t\alpha_tR_{t,p}\right\rangle},
\end{equation}
where $N_{t,p}$ is the weighted count of tracer $t$ in pixel $p$ and $\alpha_t$ is the ratio of the weighted data and random counts of the shell. The overdensity is smoothed with a Gaussian beam of dispersion $\sigma_{\rm tid}=\beta\,{\rm med}(\Reff)/\chi_c$, with $\beta=1$ in the baseline, that is, the angular median radius of the voids at the comoving distance $\chi_c$ of the shell center (between $0.74^\circ$ and $2.5^\circ$ for BOSS and $0.65^\circ$ and $1.0^\circ$ for the quasars), and the projected potential $\Phi_{\rm p}$ solves $\nabla^2\Phi_{\rm p}=\delta_p$ on the sphere. In terms of the spherical-harmonic coefficients of the overdensity, $\delta_{\ell m}$, at multipole $\ell$, $\Phi_{{\rm p},\ell m}=-\delta_{\ell m}\,e^{-\ell(\ell+1)\sigma_{\rm tid}^2/2}/[\ell(\ell+1)]$ for $\ell\ge2$. The trace-free part of the projected tidal tensor $T_{ij}=\nabla_i\nabla_j\Phi_{\rm p}$ is a spin-2 field with $E$-mode coefficients ${}_2E_{\ell m}=[(\ell+2)!/(\ell-2)!]^{1/2}\Phi_{{\rm p},\ell m}$, from which we synthesize the two Stokes-like maps $Q\propto T_{\vartheta_{\rm s}\vartheta_{\rm s}}-T_{\varphi_{\rm s}\varphi_{\rm s}}$ and $U\propto2T_{\vartheta_{\rm s}\varphi_{\rm s}}$, with $(\vartheta_{\rm s},\varphi_{\rm s})$ the colatitude and longitude. At the void center, the position angle of the eigenvector of $T_{ij}$ with the smallest eigenvalue, the axis of least compression, measured from north through east, is
\begin{equation}\label{eq:psi}
\psi_{\rm tid}=-\tfrac12\,{\rm atan2}(U,Q)\ \bmod\ 180^\circ,
\end{equation}
and $a_{\rm tid}=2(Q^2+U^2)^{1/2}$, the difference between the two eigenvalues, measures how anisotropic the local field is. The position angle of void $i$ used in the stacks is $\psi_i=\psi_{{\rm tid},i}$.

\emph{Axes and sign convention.} We use two sets of axes. The tidal axes $\hat{\boldsymbol e}_{\min}$, $\hat{\boldsymbol e}_{\rm int}$ and $\hat{\boldsymbol e}_{\max}$ are the eigenvectors of the tidal tensor, ordered by increasing eigenvalue. A positive eigenvalue means that the surrounding matter compresses the region along that direction. The smallest eigenvalue, which is negative around a void because the trace of the tensor is the local density contrast, means that the surrounding structures pull matter apart along $\hat{\boldsymbol e}_{\min}$, the axis of least compression, which we also call the stretching axis. The stretching acts in both senses, toward $+\hat{\boldsymbol e}_{\min}$ and $-\hat{\boldsymbol e}_{\min}$, so the axis is a direction without a sense, and position angles are defined modulo $180^\circ$. On the sky we use the projection of this axis, with position angle $\psi_{\rm tid}$; the angle $\Delta\phi$ of the stacks is measured from it, and $\kappa_2>0$ means more convergence along the stretching axis than perpendicular to it. The shape axes $\hat{\boldsymbol e}_1$, $\hat{\boldsymbol e}_2$ and $\hat{\boldsymbol e}_3$ are the eigenvectors of the second-moment tensor of the volume of a void (Appendix~\ref{app:theory}), along its major, intermediate and minor semi-axes, $a\ge b\ge c$; they are used only in Sect.~\ref{sec:sims}. We verified Eq.~(\ref{eq:psi}) on synthetic maps with elongated Gaussian overdensities of axis ratio 6 at position angles between $0^\circ$ and $135^\circ$, placed at three positions on the sphere (up to a declination of $60^\circ$), and all angles are recovered to better than $2^\circ$. Voids where the completeness, smoothed on $2\sigma_{\rm tid}$, is below 0.8 at the center are dropped, since their tidal field is distorted by the survey edge. This keeps 10\,623 BOSS voids (93\%) and 11\,694 quasar voids (71\%). All the galaxies of each shell are used for the tidal field, not only the diluted samples that define the voids, to reduce its shot noise.

\subsection{Estimators}\label{sec:rings}

Each void $i$ subtends the angle $\theta_{v,i}=R_{{\rm eff},i}/\chi(z_i)$, and we measure the convergence in ten rings of angular separation $\vartheta$ from the void center, $x_k\theta_{v,i}\le\vartheta<x_{k+1}\theta_{v,i}$, with $x_k=0,0.25,\dots,2.5$. With $\kappa_p$ the filtered convergence in pixel $p$, $\Delta\phi_p$ the position angle of the pixel measured from the tidal axis, $m_p\in\{0,1\}$ the mask and $N_{ik}$ the number of pixels in ring $k$, we accumulate
\begin{equation}\label{eq:S}
S^{(0)}_{ik}=\sum_{p\in k}\frac{m_p\kappa_p}{N_{ik}},\qquad S^{(2,\bar2)}_{ik}=\sum_{p\in k}\frac{2m_p\kappa_p}{N_{ik}}\left\{\begin{array}{l}\cos2\Delta\phi_p\\ \sin2\Delta\phi_p\end{array}\right.,
\end{equation}
and the covered fraction $C_{ik}=\sum_{p\in k}m_p/N_{ik}$, and the stacked profiles are $\kappa_m(x_k)=\sum_iw_iS^{(m)}_{ik}/\sum_iw_iC_{ik}$ for $m=0,2,\bar2$. For a field $\kappa=\kappa_0+\kappa_2\cos2\Delta\phi+\kappa_{\bar2}\sin2\Delta\phi$ the estimators return the three coefficients. The monopole $\kappa_0$ is the usual void profile, $\kappa_2>0$ means more convergence along the tidal axis than across it, and $\kappa_{\bar2}$, an elongation at $45^\circ$ from the axis, vanishes by parity and is our null test. A void is kept if at least 90\% of its $2.5\,\theta_v$ disk is unmasked, which leaves 9\,826 BOSS and 10\,384 quasar voids for PR4. Each void is weighted by the inverse variance of the mean convergence inside $1.25\,\theta_v$ over its random copies, $w_i$, which down-weights small voids whose inner disk contains few modes of the filtered map. Both maps are band-limited, so we measure each void on the coarsest degraded map whose pixel side is at most one sixth of the ring width; the profiles differ from those at the native resolution by at most $0.06\sigma$, and the computing time decreases by a factor of 25. Injecting elongated negative Gaussian profiles with known position angles into a noiseless map, the estimator recovers $\kappa_2<0$ inside the void, the sign of $\kappa_2$ flips when the angles are rotated by $90^\circ$, and $\kappa_{\bar2}$ is consistent with zero.

\begin{figure*}[t]
\centering
\includegraphics[width=0.7\textwidth]{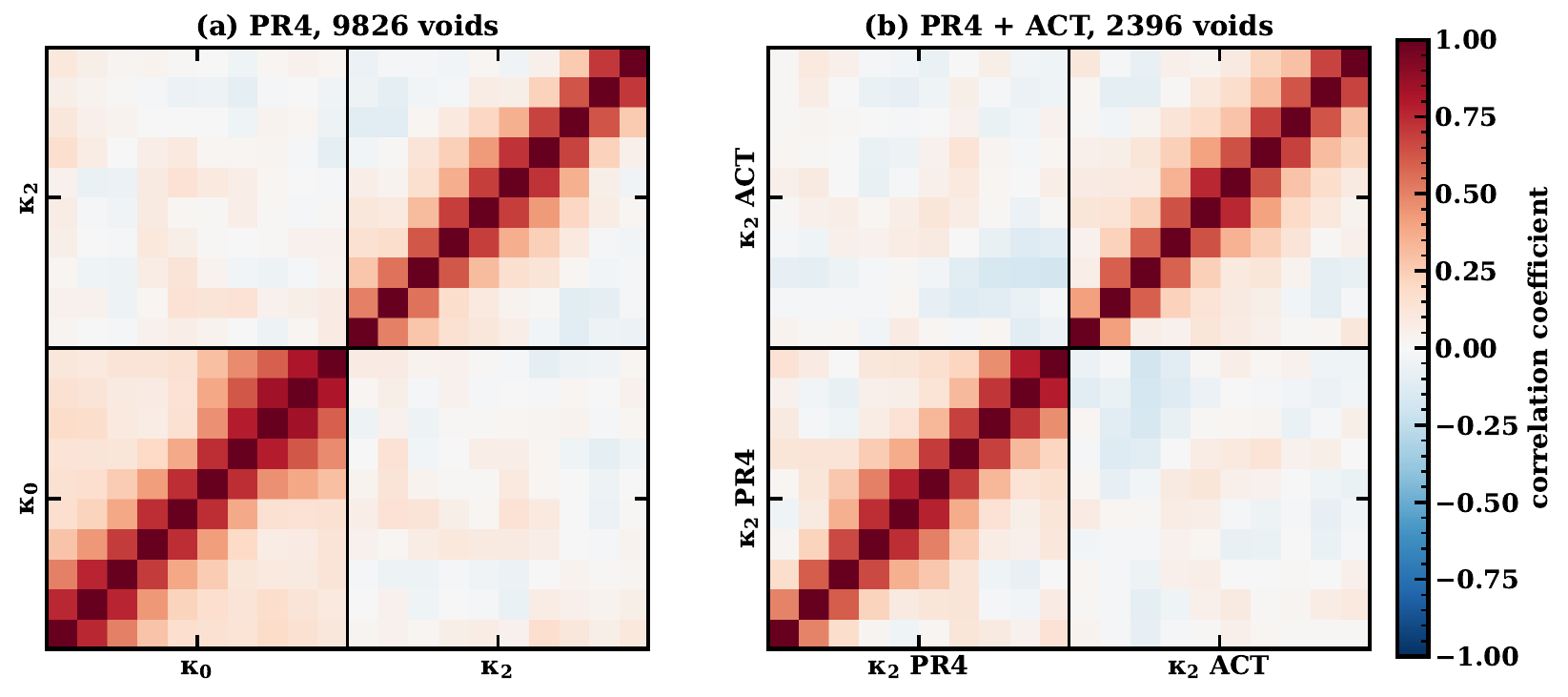}
\caption{Correlation matrices $r_{jk}=\hat C_{jk}/(\hat C_{jj}\hat C_{kk})^{1/2}$ of the BOSS stacks oriented by the tidal field, from the 200 random realizations. (a) PR4, monopole and quadrupole (10 rings each, from 0 to $2.5\,\theta_v$), 9\,826 voids. (b) Quadrupole of PR4 and ACT for the 2\,396 voids covered by both maps, with the cross-covariance from the shared random centers.}
\label{fig:cov}
\end{figure*}

The background and the covariance come from $N_s=200$ random realizations of each catalog, in which every void keeps its $z_i$, $R_{{\rm eff},i}$ and $\psi_i$, but its center is drawn uniformly within the survey footprint and the lensing mask, with the same random centers for both maps in the joint fit. The net profile is $\boldsymbol d=\boldsymbol\kappa^{\rm data}-\langle\boldsymbol\kappa^{(r)}\rangle_r$, and its covariance $\hat C$ is the sample covariance of the realizations; since these sample the real maps, $\hat C$ includes the reconstruction noise, the lensing by unrelated structures, and the residual systematics of the maps. We correct the inverse covariance for the finite number of realizations, $\hat C^{-1}_{\rm unb}=(N_s-N_b-2)\hat C^{-1}/(N_s-1)$, with $N_b$ the length of the data vector \citep{Hartlap2007}, and quote $\chi^2_{\rm null}=\boldsymbol d^{\rm T}\hat C^{-1}_{\rm unb}\boldsymbol d$ and the significance ${\rm SNR}=[\max(\chi^2_{\rm null}-N_b,0)]^{1/2}$. For a template $\boldsymbol t$ we fit the amplitude
\begin{equation}\label{eq:amp}
A=\frac{\boldsymbol t^{\rm T}\hat C^{-1}_{\rm unb}\boldsymbol d}{\boldsymbol t^{\rm T}\hat C^{-1}_{\rm unb}\boldsymbol t},\qquad\sigma_A=\frac{[1+B(N_b-1)]^{1/2}}{(\boldsymbol t^{\rm T}\hat C^{-1}_{\rm unb}\boldsymbol t)^{1/2}},
\end{equation}
where $B=(N_s-N_b-2)/[(N_s-N_b-1)(N_s-N_b-4)]$ propagates the noise of $\hat C$ into the error \citep{Dodelson2013}. Figure~\ref{fig:cov} shows the correlation matrices of the BOSS stacks. Adjacent rings are correlated at up to 0.84 for the monopole and 0.73 for the quadrupole, because the filtered map is correlated over more than one ring width, and the correlation drops to 0.47 and 0.24 three rings apart. The monopole and the quadrupole are nearly independent ($|r|<0.16$ for every pair of rings), as expected from the orthogonality of the angular weights. The full matrices enter every fit.

 To combine PR4 and ACT we split the voids into two disjoint sets, those covered only by PR4, fitted with the PR4 profile, and those covered by both maps, fitted with the concatenated PR4 and ACT profiles and their cross-covariance from the shared random centers, with the template of each map passed through its own filter; the combined amplitude is the inverse-variance sum of the two sets. The random centers of each set are drawn in the region of its voids, so that the background is that of the same part of the map; for the first set, the $2.5\,\theta_v$ disk of each random copy must be less than 90\% covered by ACT.

\subsection{Templates}\label{sec:templates}

The templates are the same stacks measured on simulated voids (Appendix~\ref{app:templates}). For BOSS, we select the most massive halos of the AbacusSummit halo light cone in slices of $\Delta z=0.0125$ at the BOSS density, find and orient voids exactly as in the data, and stack the Born convergence of all the matter at $z<0.8$, which produces nearly all the convergence correlated with voids at $z<0.6$. For the quasars, we match the DR1 $n(z)$ of the quasars and of the ELGs plus quasars in the light cone to $z=2$, with redshift-space positions and a redshift error of $150\,\kms$, and stack the full Born CMB convergence. Both templates are filtered as the data.

\section{Results}\label{sec:results}

\begin{table}
\caption{Oriented stacks: $\chi^2_{\rm null}$ for 10 rings (significance in parentheses) and template amplitudes. $N$ is the number of voids that pass the coverage cut of each map.}
\label{tab:results}
\centering\footnotesize\setlength{\tabcolsep}{2.6pt}
\begin{tabular}{llrccc}
\toprule
Sample & Map & $N$ & $\kappa_0$ & $\kappa_2$ & $\kappa_{\bar2}$ \\
\midrule
BOSS & PR4 & 9\,826 & 23.2 ($3.6\sigma$) & 24.2 ($3.8\sigma$) & 5.8 \\
 & ACT & 2\,636 & 28.1 ($4.3\sigma$) & 13.5 ($1.9\sigma$) & 11.4 \\
Quasars & PR4 & 10\,384 & 23.3 ($3.7\sigma$) & 34.4 ($4.9\sigma$) & 6.8 \\
 & ACT & 3\,873 & 43.9 ($5.8\sigma$) & 16.8 ($2.6\sigma$) & 8.6 \\
\midrule
 & & & $A_{\kappa_0}$ & $A_{\kappa_2}$ & $A_{\kappa_{\bar2}}$ \\
\midrule
BOSS & PR4 & 9\,826 & $0.63\pm0.15$ & $0.81\pm0.19$ & $0.09\pm0.20$ \\
 & PR4+ACT & 9\,826 & $0.62\pm0.14$ & $0.75\pm0.18$ & $0.03\pm0.19$ \\
Quasars & PR4 & 10\,384 & $0.50\pm0.13$ & $0.76\pm0.17$ & $0.05\pm0.17$ \\
 & ACT & 3\,873 & $0.96\pm0.18$ & $0.60\pm0.22$ & $-0.06\pm0.22$ \\
 & PR4+ACT & 10\,384 & $0.49\pm0.13$ & $0.79\pm0.14$ & $-0.04\pm0.14$ \\
\bottomrule
\end{tabular}
\end{table}

\begin{figure*}[t]
\centering
\includegraphics[width=0.9\textwidth]{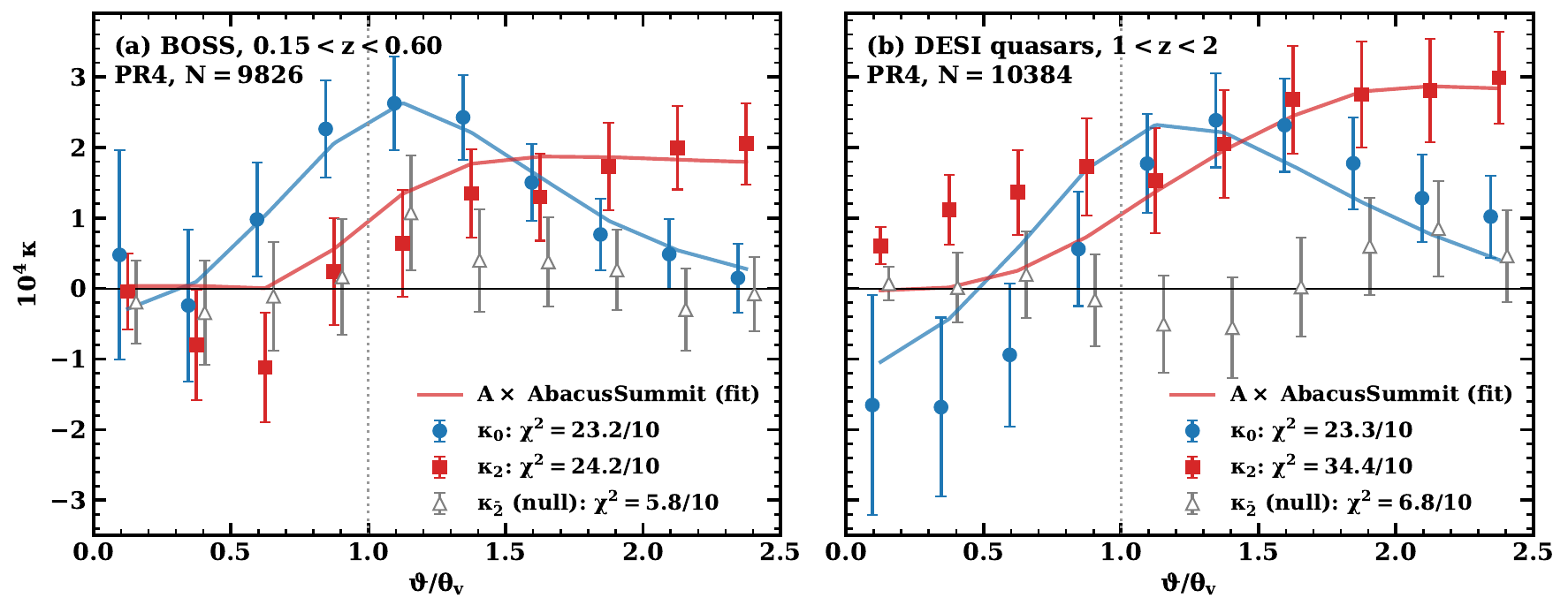}
\caption{PR4 convergence around Sparkling voids oriented by the tidal field: monopole $\kappa_0$, quadrupole $\kappa_2$ along the axis of least compression, and the $45^\circ$ null $\kappa_{\bar2}$ (offset horizontally for clarity), against the angular distance in units of the void radius. The lines are the AbacusSummit templates scaled by the fitted amplitudes of Table~\ref{tab:results}. (a) BOSS voids, oriented by the BOSS galaxies. (b) Quasar voids, oriented by the DESI ELGs and quasars relative to the DR1 random catalogs. The dotted line marks the void radius.}
\label{fig:stack}
\end{figure*}

\subsection{BOSS voids}\label{sec:boss}

\begin{figure*}[t]
\centering
\includegraphics[width=0.92\textwidth]{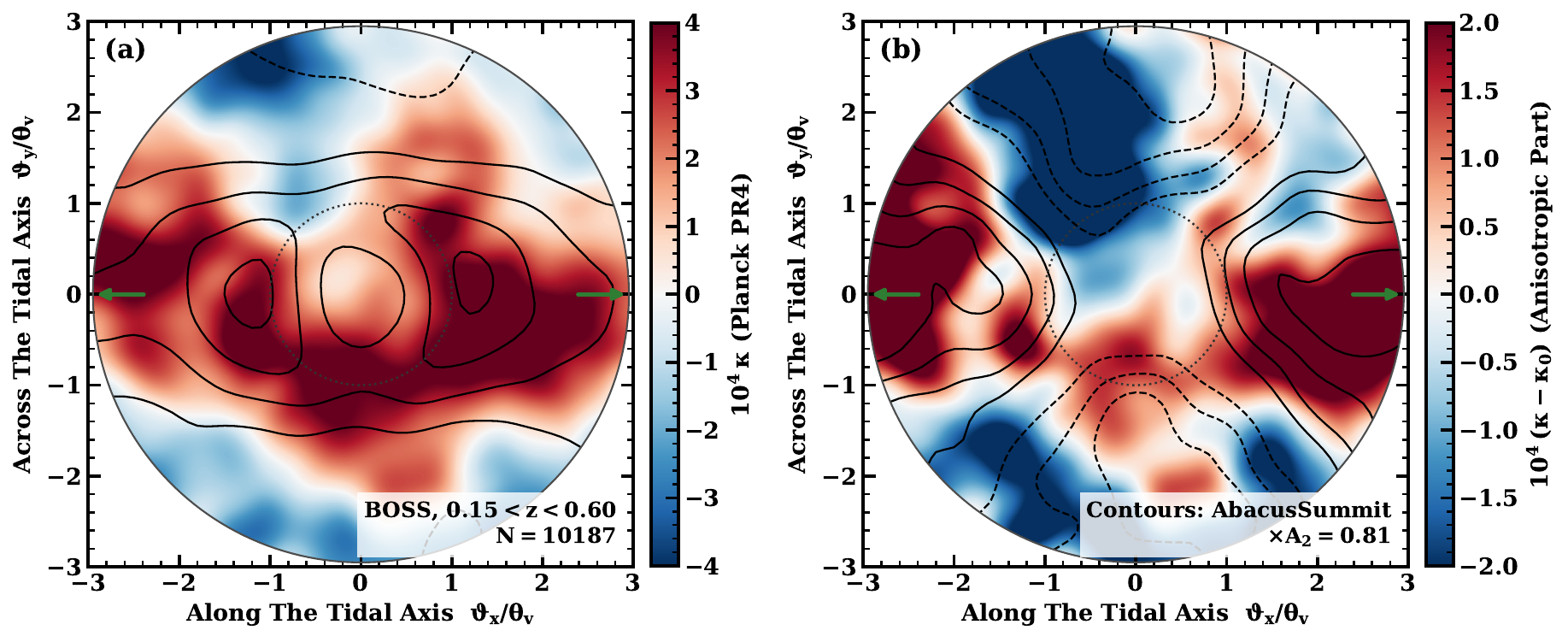}
\caption{Stacked PR4 convergence around the BOSS voids oriented by the tidal field, in units of the void angular radius $\theta_v$, with the tidal axis horizontal (green arrows); the dotted circle marks $\theta_v$, and the image is smoothed with a Gaussian of $0.15\,\theta_v$ for display. (a) Full stack. (b) Anisotropic part, the stack minus its ring average. Contours are the AbacusSummit template, scaled by $A_{\kappa_0}=0.63$ in (a) and $A_{\kappa_2}=0.81$ in (b), with negative levels dashed. The stack is unweighted and uses the 10\,187 voids whose centers are unmasked.}
\label{fig:stack2d}
\end{figure*}

Table~\ref{tab:results} and Fig.~\ref{fig:stack}a summarize the stacks. For the BOSS voids, we find the PR4 quadrupole at $3.8\sigma$, while the $45^\circ$ component is consistent with zero ($\chi^2=5.8$ for 10 rings). The quadrupole is close to zero inside the void and positive outside, rising to $\kappa_2\simeq2\times10^{-4}$ at 2--$2.5\,\theta_v$. This result indicates that \textbf{the walls and filaments that bound the voids carry more mass along the axis of least compression than across it.} Figure~\ref{fig:stack2d} shows the same signal as an image. Around each void we lay a grid of $61\times61$ points $\boldsymbol\vartheta=(\vartheta_x,\vartheta_y)$, with $|\vartheta_x|,|\vartheta_y|\le3$ in units of $\theta_v$ and $\vartheta_x$ along the tidal axis, and read the filtered map at the sky positions $\hat{\boldsymbol n}_v(\boldsymbol\vartheta)=\boldsymbol\vartheta_v+\theta_v\mathsf R_{\psi_v}\boldsymbol\vartheta$, with $\boldsymbol\vartheta_v$ the void center and $\mathsf R_{\psi_v}$ the rotation by its position angle. The stack is
\begin{equation}\label{eq:stack2d}
\bar\kappa(\boldsymbol\vartheta)=\frac{\sum_v\kappa[\hat{\boldsymbol n}_v(\boldsymbol\vartheta)]\,M[\hat{\boldsymbol n}_v(\boldsymbol\vartheta)]}{\sum_vM[\hat{\boldsymbol n}_v(\boldsymbol\vartheta)]}-\bar\kappa_{\rm rand}(|\boldsymbol\vartheta|),
\end{equation}
where $M$ is the mask and $\bar\kappa_{\rm rand}$ is the ring average of the same stack around ten times as many random centers, which removes the isotropic signal not tied to the voids. The anisotropic part of the image has positive lobes along the tidal axis and negative lobes across it, with the pattern of the template.

Table~\ref{tab:rings} lists the quadrupole ring by ring. For BOSS the four outer rings, at 1.5--$2.5\,\theta_v$, carry most of the signal, at 2.1--$3.6\sigma$ each; the two rings at 0.25--$0.75\,\theta_v$ are negative at about $1\sigma$, which would correspond to a void whose center is emptier along the axis, as the faster outflow along it suggests (Sect.~\ref{sec:sims}), but the template predicts a quadrupole close to zero there, where the elongation of the void across the axis and the outflow along it contribute with opposite signs.

\begin{table}
\caption{Oriented quadrupole ring by ring: $10^4\kappa_2$ and, in parentheses, its significance $\kappa_2/\sigma$ from the diagonal of the covariance, in rings of $\vartheta/\theta_v$.}
\label{tab:rings}
\centering\footnotesize\setlength{\tabcolsep}{4pt}
\begin{tabular}{lccc}
\toprule
$\vartheta/\theta_v$ & BOSS, PR4 & Quasars, PR4 & Quasars, ACT \\
\midrule
0--0.25 & $-0.04$ ($-0.1$) & 0.61 (2.3) & 1.36 (1.4) \\
0.25--0.5 & $-0.80$ ($-1.0$) & 1.11 (2.3) & 1.96 (1.5) \\
0.5--0.75 & $-1.12$ ($-1.4$) & 1.36 (2.3) & 0.33 (0.3) \\
0.75--1 & 0.24 (0.3) & 1.73 (2.5) & 1.52 (1.0) \\
1--1.25 & 0.64 (0.8) & 1.53 (2.1) & 2.27 (1.5) \\
1.25--1.5 & 1.35 (2.1) & 2.05 (2.7) & 2.85 (1.8) \\
1.5--1.75 & 1.30 (2.1) & 2.68 (3.5) & 4.22 (2.9) \\
1.75--2 & 1.73 (2.8) & 2.75 (3.7) & 3.94 (2.7) \\
2--2.25 & 2.00 (3.4) & 2.81 (3.8) & 3.68 (2.6) \\
2.25--2.5 & 2.05 (3.6) & 2.99 (4.6) & 3.26 (2.4) \\
\bottomrule
\end{tabular}
\end{table}

Relative to the $\Lambda$CDM template, the amplitudes are $A_{\kappa_0}=0.63\pm0.15$ and \textbf{$A_{\kappa_2}=0.81\pm0.19$, a $4.3\sigma$ detection of the oriented quadrupole consistent with $\Lambda$CDM}, with $\chi^2=4.9$ for 9 degrees of freedom. Adding the 2\,396 voids covered by ACT gives $A_{\kappa_2}=0.75\pm0.18$ ($4.1\sigma$). The templates built from two other phases of the simulation give $A_{\kappa_2}=0.82\pm0.20$ and $0.62\pm0.15$, so the template uncertainty from sample variance, 0.11, is smaller than the statistical error (Table~\ref{tab:phases}).

\begin{table}
\caption{Amplitudes of the BOSS stacks with PR4 for templates built from three independent phases of the AbacusSummit base simulation, and for three smoothing scales of the tidal field, $\sigma_{\rm tid}=\beta\,{\rm med}(\Reff)/\chi_c$. The smoothing rows give the voids that pass the coverage cut and $\chi^2_{\rm null}$ for 10 rings (significance).}
\label{tab:phases}
\centering\footnotesize\setlength{\tabcolsep}{3pt}
\begin{tabular}{lccc}
\toprule
Template & $A_{\kappa_0}$ & $A_{\kappa_2}$ & $A_{\kappa_{\bar2}}$ \\
\midrule
ph000 & $0.63\pm0.14$ & $0.81\pm0.19$ & $0.09\pm0.20$ \\
ph001 & $0.61\pm0.14$ & $0.82\pm0.20$ & $0.06\pm0.21$ \\
ph002 & $0.51\pm0.12$ & $0.62\pm0.15$ & $0.06\pm0.15$ \\
Mean, scatter & 0.58, 0.06 & 0.75, 0.11 & --- \\
\midrule
Smoothing & $N$ & $\kappa_2$ & $\kappa_{\bar2}$ \\
\midrule
$\beta=0.5$ & 10\,132 & 30.3 ($4.5\sigma$) & 7.9 \\
$\beta=1$ & 9\,826 & 24.2 ($3.8\sigma$) & 5.8 \\
$\beta=2$ & 8\,847 & 12.2 ($1.5\sigma$) & 8.8 \\
\bottomrule
\end{tabular}
\end{table}

The smoothing of the tidal field, $\beta=1$, was fixed before the stacks were measured. Repeating the full BOSS analysis, from the tidal maps to the random realizations, with half and twice this scale gives the quadrupole at $4.5\sigma$ and $1.5\sigma$ (Table~\ref{tab:phases}), while the $45^\circ$ component stays null and the monopole changes only through the selection. This suggests that the relevant tidal field is that at the scale of the void or below, since smoothing over twice the void radius mixes the tides of neighboring structures. We keep $\beta=1$ as the baseline, since the scale was not chosen on the data and the templates were built with it. When each void is rotated by a random angle, none of 100 shuffled stacks reaches the measured $\chi^2$ ($p<0.01$), so the signal is tied to the tidal direction and not to the ring geometry or to the map (Appendix~\ref{app:nulls}).

\subsection{Quasar voids}\label{sec:qso}

We also analyze the quasar voids at $1<z<2$, where the CMB lensing kernel peaks. Their tidal field must be measured relative to the DR1 random catalogs Eq.~(\ref{eq:deltaran}); with the completeness map alone the quadrupole is lost (Appendix~\ref{app:nulls}), since the pattern of passes of the survey has the angular scale of the tidal smoothing. \textbf{With the randoms, the quadrupole of the 10\,384 quasar voids is detected at $4.9\sigma$ with PR4} ($\chi^2_{\rm null}=34.4$ for 10 rings, Fig.~\ref{fig:stack}b); none of 100 stacks with shuffled orientations reaches it (95th percentile 16.8), and the $45^\circ$ component is null ($\chi^2=6.8$). ACT gives $\chi^2_{\rm null}=16.8$ for the 3\,873 voids it covers, also above all its shuffled stacks (95th percentile 14.6).

\begin{figure*}[t]
\centering
\includegraphics[width=0.9\textwidth]{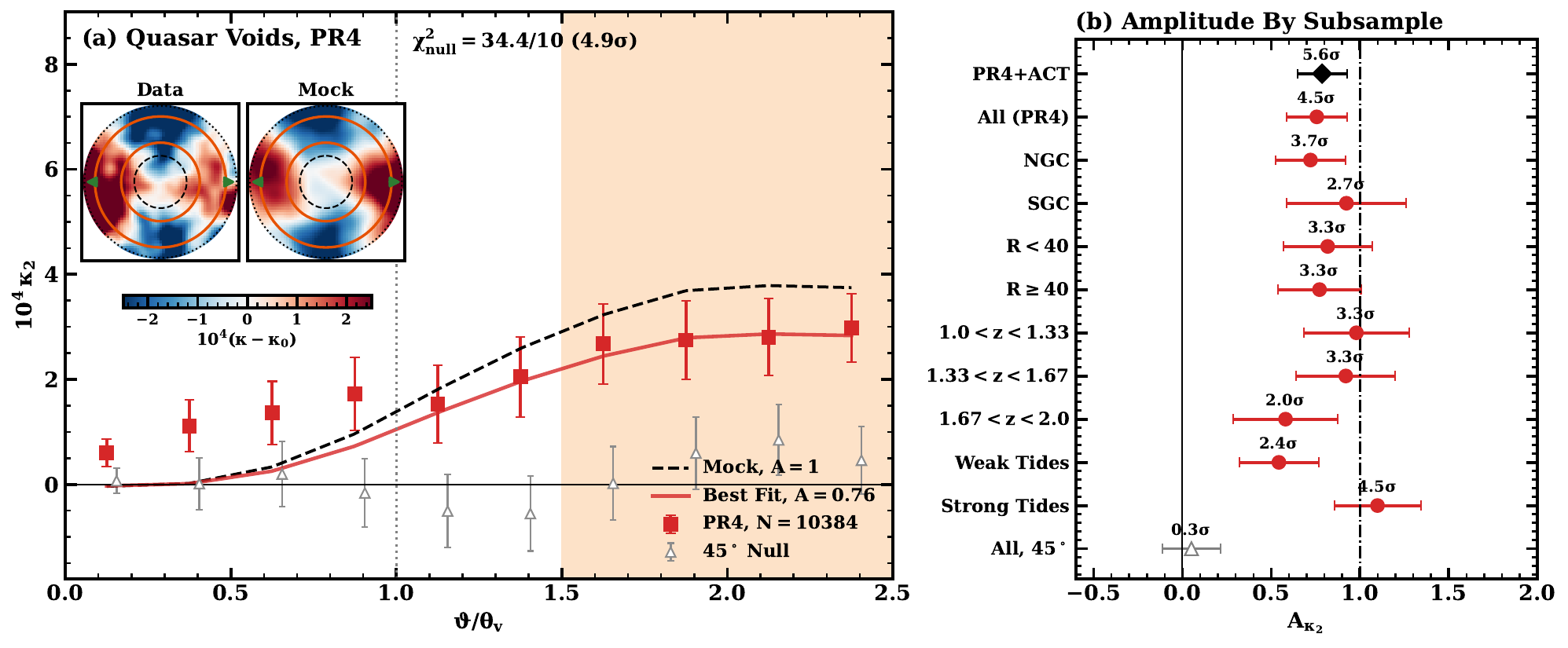}
\caption{Oriented quadrupole of the DESI DR1 quasar voids at $1<z<2$ with PR4. (a) $\kappa_2$ of the 10\,384 voids inside the PR4 mask (squares) and the $45^\circ$ null (triangles), in 10 rings of width $0.25\,\theta_v$; errors from the 200 random realizations. The dashed line is the light-cone template for $A=1$ and the solid line the best fit, $A=0.76\pm0.17$; the shaded band marks the rings where $\kappa_2>3\sigma$. The insets show the anisotropic part, $\kappa-\kappa_0$, of the two-dimensional stack of the data and of the template scaled by the best fit, on the same color scale and smoothed by $0.15\,\theta_v$, with the tidal axis horizontal (arrows); circles of radius $\theta_v$ (dashed) and $2.9\,\theta_v$ (dotted), and the rings of the shaded band (orange). (b) Best-fit amplitude for PR4+ACT (diamond), for all voids with PR4, the two Galactic caps, the voids below and above the median radius of $40\hmpc$, three bins of redshift, the voids with tidal anisotropy $a_{\rm tid}$ below and above its median, and the $45^\circ$ component; the numbers above each point give the significance. The dash-dotted line marks $A=1$ and the solid line $A=0$. All splits use the template of the full sample.}
\label{fig:qsosplits}
\end{figure*}

\begin{figure*}[t]
\centering
\includegraphics[width=0.92\textwidth]{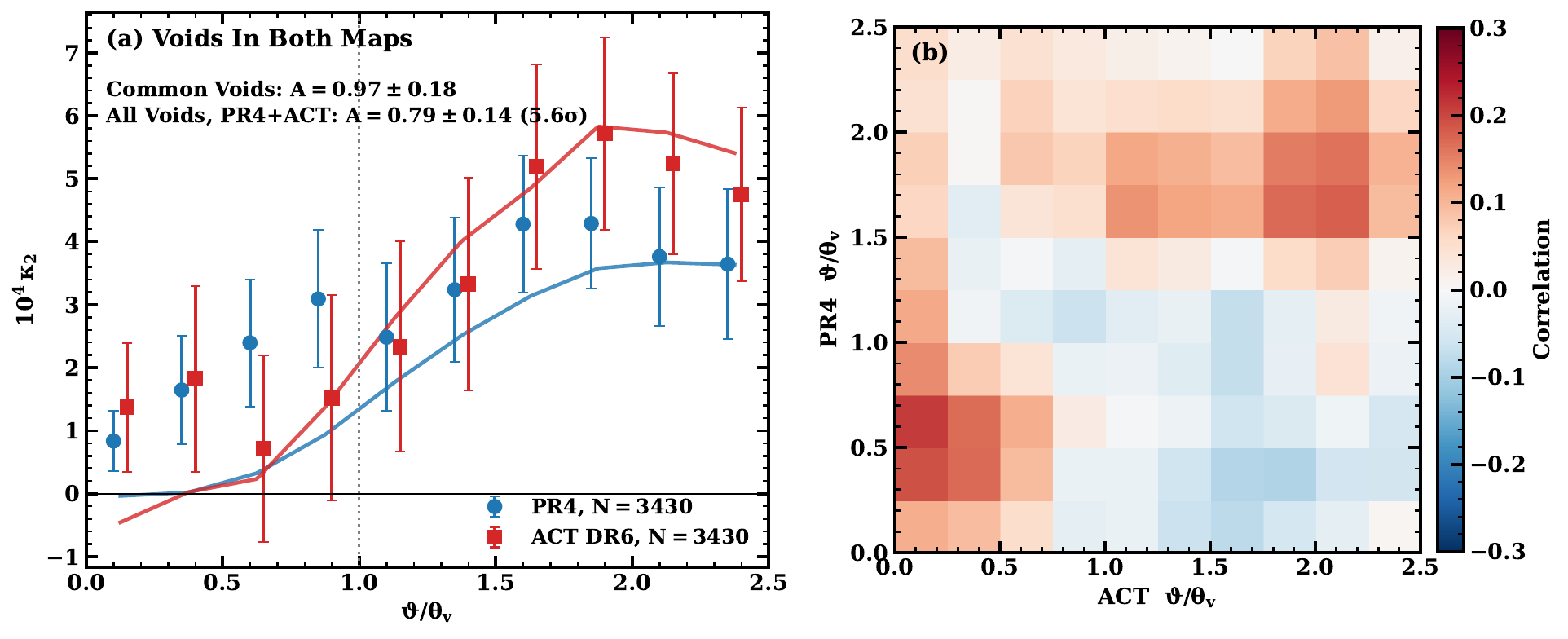}
\caption{Joint stack of the quasar voids on PR4 and ACT DR6. (a) $\kappa_2$ of the 3\,430 voids covered by both maps with PR4 (circles) and ACT (squares), with the same random centers for both maps; the points are offset slightly for clarity and the error bars are the diagonal errors. The lines are the template of each map, which differ because of the different Wiener filters, times the amplitude of these voids, $A=0.97\pm0.18$. (b) Correlation coefficient between the PR4 bins (vertical axis) and the ACT bins (horizontal axis) over the 200 realizations, applied to both maps at once. The correlation is at most 0.21, largest inside $0.5\,\theta_v$ and in the walls at 1.5--2.5$\,\theta_v$, where both maps measure the lensing of the same voids; it is included in the joint fit.}
\label{fig:qsojoint}
\end{figure*}

Relative to the light-cone template, PR4 gives $A_{\kappa_0}=0.50\pm0.13$ and $A_{\kappa_2}=0.76\pm0.17$, and ACT $A_{\kappa_0}=0.96\pm0.18$ and $A_{\kappa_2}=0.60\pm0.22$. Combining the 6\,954 voids covered only by PR4 with the 3\,430 voids covered by both maps gives \textbf{$A_{\kappa_2}=0.79\pm0.14$, a $5.6\sigma$ detection of the oriented quadrupole at $1<z<2$}, with $0.58\pm0.19$ and $0.97\pm0.18$ from the two sets and $-0.04\pm0.14$ for the $45^\circ$ component (Figs.~\ref{fig:qsosplits} and \ref{fig:qsojoint}). The quadrupole is consistent with $\Lambda$CDM within $1.5\sigma$. All ten rings are positive, and the signal is concentrated at $1.5\le\vartheta/\theta_v\le2.5$, where each ring exceeds $3\sigma$ with PR4 and $2.4\sigma$ with ACT. In the joint fit, the PR4 and ACT bins of the same voids are correlated by at most 0.21 (Fig.~\ref{fig:qsojoint}b).

The signal is present in every subsample (Fig.~\ref{fig:qsosplits}b): $A=0.72\pm0.20$ and $0.92\pm0.34$ in the northern and southern Galactic caps, $0.82\pm0.25$ and $0.77\pm0.23$ below and above the median radius, and $0.98\pm0.30$, $0.92\pm0.28$ and $0.58\pm0.30$ at $1.0<z<1.33$, $1.33<z<1.67$ and $1.67<z<2.0$. \textbf{The voids with the strongest tides carry most of it, with $A=1.10\pm0.24$ ($4.5\sigma$) above the median tidal anisotropy $a_{\rm tid}$, against $0.54\pm0.22$ below it}, as expected if the anisotropy of the mass follows the strength of the tidal field. The monopole of the same voids, which does not depend on the orientation, is recovered at $4.9\sigma$ in the joint fit of the 3\,430 voids covered by both maps, consistent with paper~I.

\subsection{Voids with non-spherical  shapes}\label{sec:popcorn}

Void finders that follow the boundaries of the underdense regions, such as the watershed finders ZOBOV \citep{Neyrinck2008}, VIDE \citep{Sutter2015} and Revolver \citep{Nadathur2019}, or Popcorn \citep{Paz2023}, which builds each void from the union of overlapping spheres, can assign a non-spherical shape to each void. It could then be argued that the quadrupole found here may also be obtained by orienting these voids by their own major axis, without the need for measuring the external tidal field. In order to test this relevant point, we use the Popcorn voids of paper~I, identified with the same tracers, and keep those built from several member spheres with radii above $44\hmpc$, whose shapes are less affected by shot noise. Then, we stack the PR4 convergence of the same voids twice, firstly along the projected major axis of each void, and then along the tidal axis of least compression of Sect.~\ref{sec:tidal}. We perform this test for BOSS galaxy tracers at $0.15<z<0.43$, diluted to the density of the quasars, and for DESI quasar tracers at $1<z<2$. The same procedure is also applied to the Popcorn voids of the AbacusSummit light cone, whose Born convergence has no associated noise.

\begin{table*}[t]
\caption{Quadrupole of Popcorn voids stacked along their major axis and along the tidal axis, in units of $10^{-4}$.}
\label{tab:popcorn}
\centering
\begin{tabular}{lrcccc}
\toprule
 & & \multicolumn{2}{c}{$\vartheta<\theta_v$} & \multicolumn{2}{c}{$1.5<\vartheta/\theta_v<2.5$} \\
Voids & $N$ & Shape & Tide & Shape & Tide \\
\midrule
Abacus, real & 201 & $-0.88\pm0.68$ & $0.46\pm0.70$ & $0.92\pm0.64$ & $1.86\pm0.60$ \\
Abacus, z-space & 157 & $-1.93\pm0.90$ & $0.62\pm0.87$ & $0.02\pm0.73$ & $1.71\pm0.69$ \\
BOSS & 62 & $-0.45\pm3.62$ & $-2.07\pm3.85$ & $0.48\pm2.43$ & $1.84\pm2.17$ \\
Quasars & 337 & $-1.01\pm1.65$ & $0.93\pm1.69$ & $-1.20\pm1.76$ & $1.23\pm1.86$ \\
\bottomrule
\end{tabular}
\tablefoot{Shape: stacking along the projected major axis of each void; Tide: along the tidal axis of least compression. Abacus: AbacusSummit light cone in real and redshift space; BOSS and quasars with PR4. $N$: voids with a measured tidal axis covered by the map.}
\end{table*}

\begin{figure*}[t]
\centering
\includegraphics[width=0.9\textwidth]{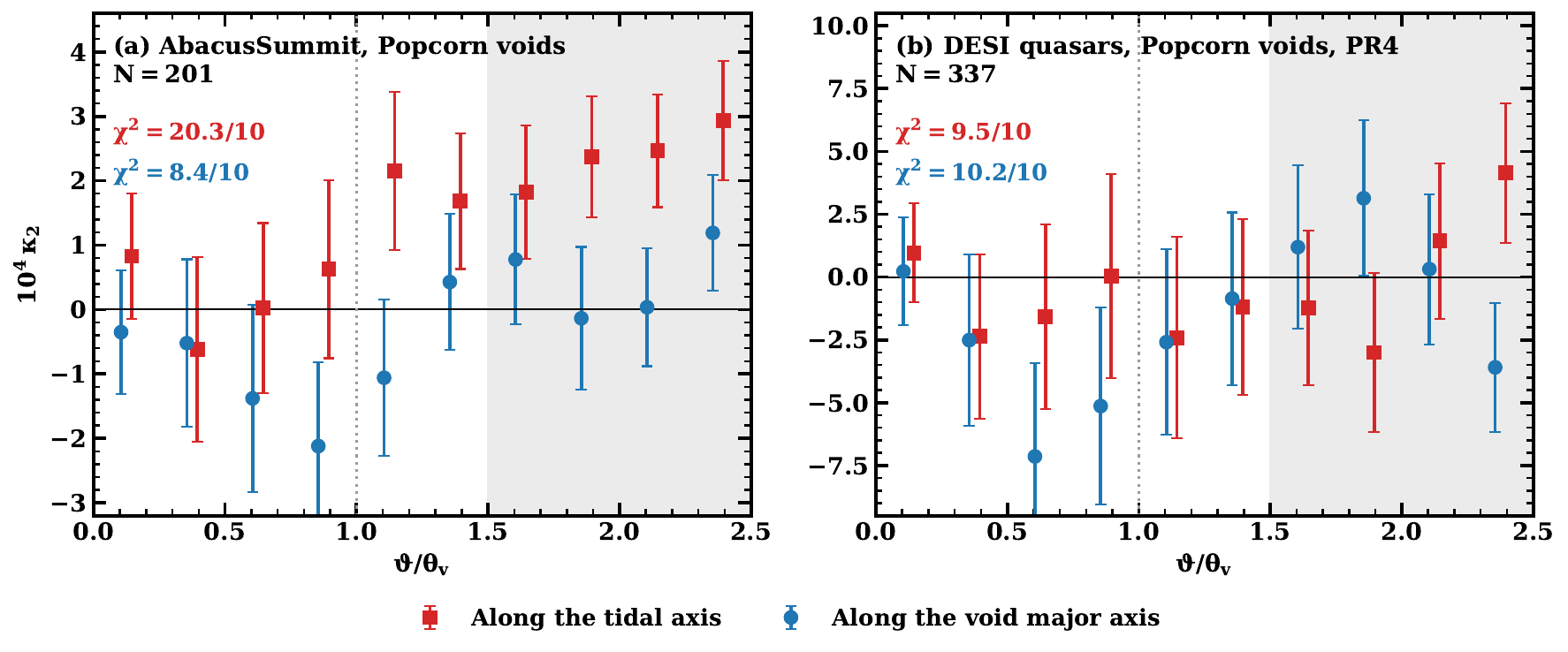}
\caption{Quadrupole $\kappa_2$ of Popcorn voids stacked along the tidal axis of least compression (red) and along the projected major axis of each void (blue). (a) AbacusSummit light cone, real space, Born convergence. (b) DESI DR1 quasars at $1<z<2$ with PR4. The shaded band marks the walls at $1.5<\vartheta/\theta_v<2.5$, and $\chi^2$ is computed with respect to zero for the 10 rings.}
\label{fig:popcorn}
\end{figure*}

Table~\ref{tab:popcorn} and Fig.~\ref{fig:popcorn} show the results considering both the interior of the voids and their walls. In the simulations, the Popcorn voids stacked along the tidal axis give a positive quadrupole in the walls, $\kappa_2=(1.86\pm0.60)\times10^{-4}$, as found for the Sparkling voids. The same voids stacked along their major axis give half this value, consistent with zero, and a negative quadrupole in the interior, since the deficit of mass extends further along the major axis, Eq.~(\ref{eq:k2model}). In redshift space the difference is larger, with $(0.02\pm0.73)\times10^{-4}$ in the walls along the major axis against $(1.71\pm0.69)\times10^{-4}$ along the tidal axis. The two axes are not correlated at this tracer density, unlike those of the denser halo voids of Sect.~\ref{sec:sims}: the mean of $\cos2\Delta\psi$, with $\Delta\psi$ the relative angle between them, is $-0.03\pm0.05$ in the simulations and $-0.05\pm0.04$ for the quasar voids. For the data, only 62 BOSS voids and 337 quasar voids have both axes measured, and both stacking results are consistent with zero, as expected for such small samples.

These results show that the interior shape of a void, as measured with sparse tracers, carries only limited information on the anisotropy of the mass in its wall and surroundings. The quadrupole of the walls as produced by the tidal field of the surrounding structures reflects the accumulation of matter at the ends of the axis of least compression, and it can be measured for every void, whatever its shape. This fact makes void finders that measure shapes suitable to be combined with the external tidal orientation for further studies, although we stress the fact that they are likely to have a low impact on the results.

\section{Clusters, flows and shapes along the tidal axis}\label{sec:sims}

\begin{figure*}[t]
\centering
\includegraphics[width=0.86\textwidth]{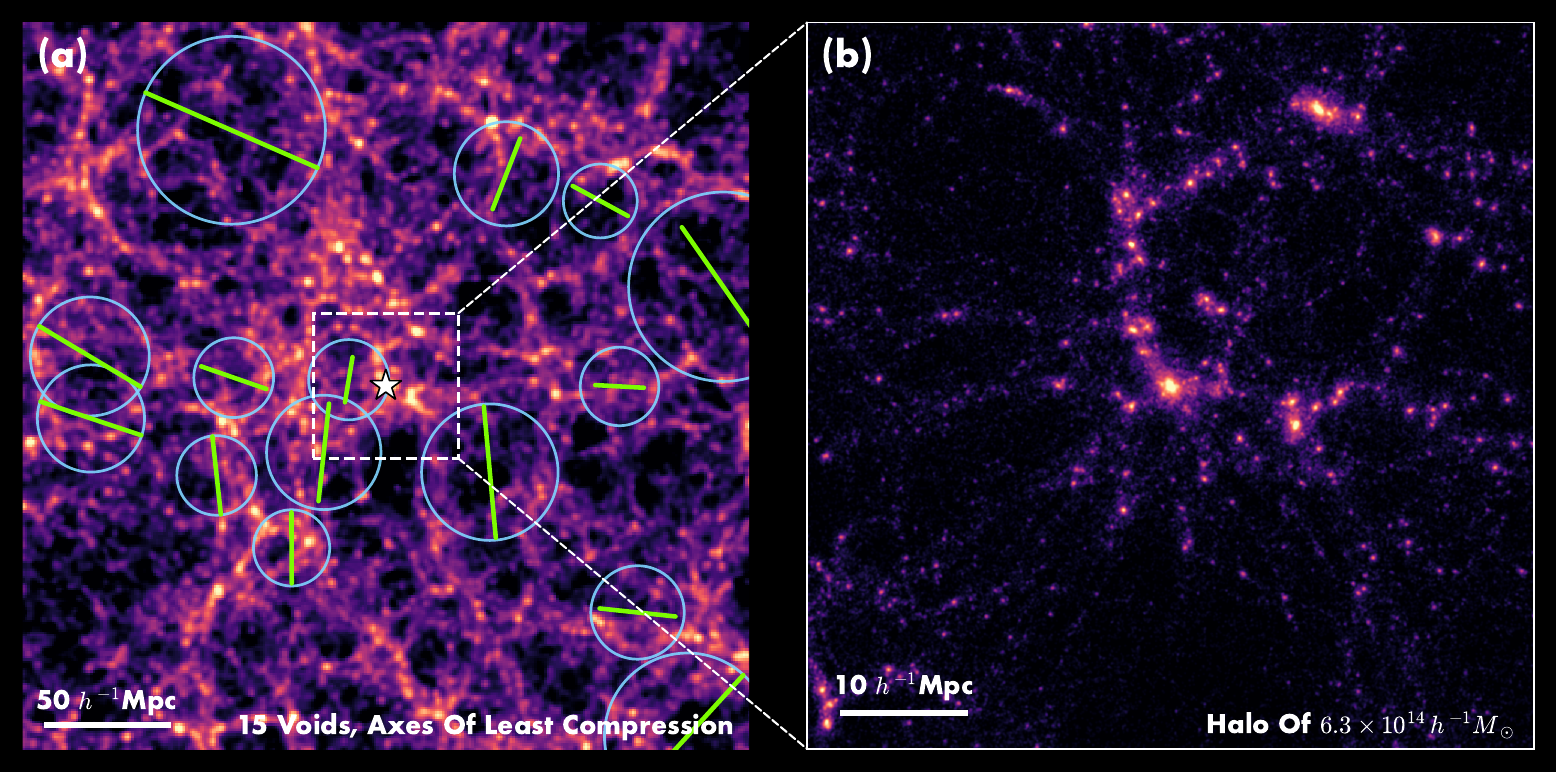}
\caption{The most massive halo, of $6.3\times10^{14}\,h^{-1}M_\odot$, in the $300\hmpc$ region of Fig.~\ref{fig:webzoom}c, and the voids around it, from a 3\% subsample of the particles. (a) Particle density projected over a slab of $65\hmpc$, with the halo at the center (star). The circles are the Sparkling voids of the halo tracers ($n_0=2.5\times10^{-4}\,h^3$Mpc$^{-3}$) centered in the slab, and the green bars are their axes of least compression, from the tidal tensor of the tracers smoothed on $20\hmpc$, projected on the plane. (b) The central $60\hmpc$ (dashed square in a), in a slice of $30\hmpc$: the filaments that feed the halo form the walls of the voids.}
\label{fig:clusterzoom}
\end{figure*}

\begin{figure*}[t]
\centering
\includegraphics[width=0.7\textwidth]{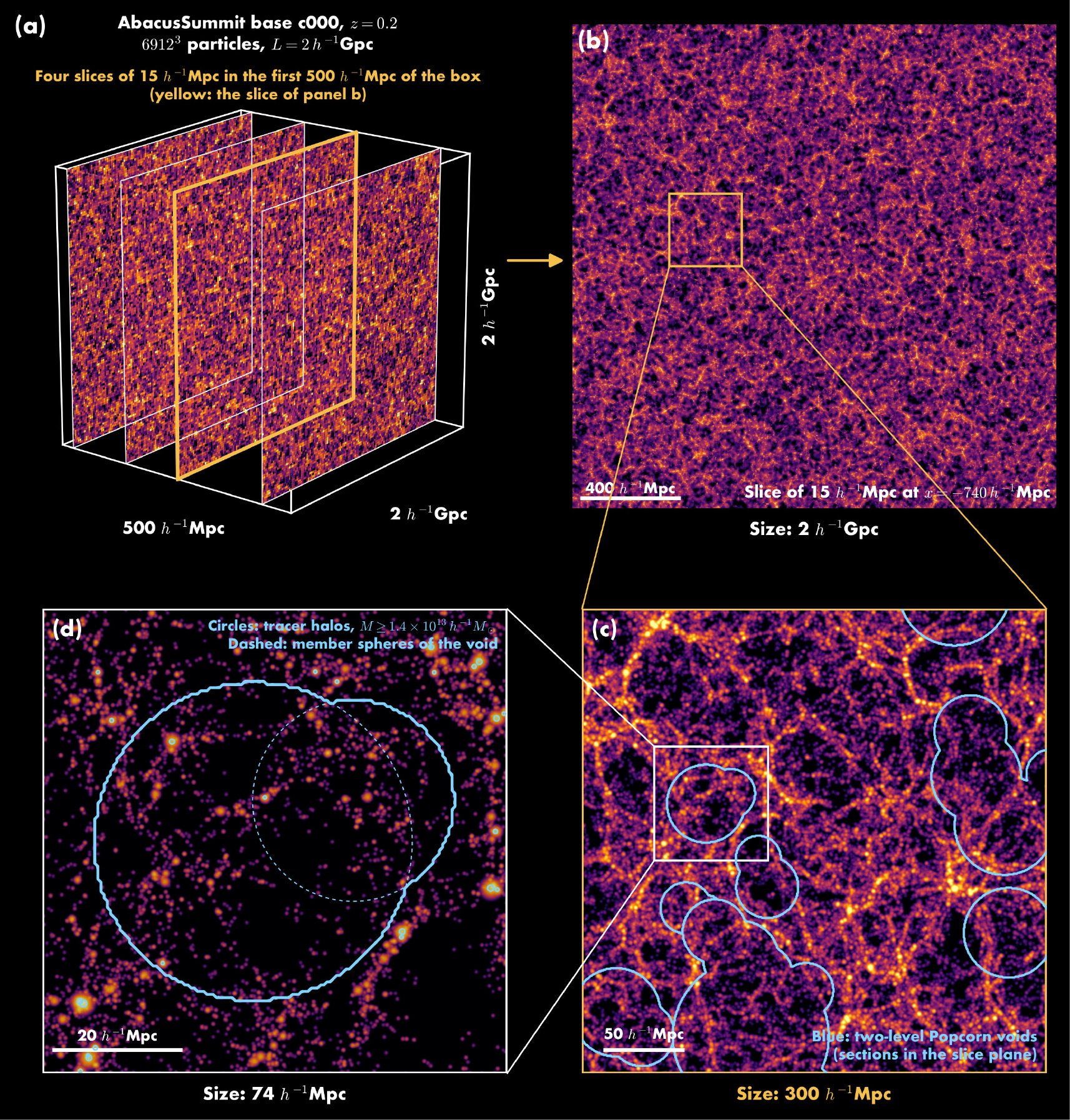}
\caption{The AbacusSummit base box at $z=0.2$. (a) The first $500\hmpc$ along $x$ of the $2\,h^{-1}$Gpc cube (the $x$ axis is stretched for clarity), with four slices of $15\hmpc$; the yellow one is used in the other panels. (b) Projected mass in that slice, from all CompaSO halos and the field particles. (c) Zoom on $300\hmpc$ (yellow square in b), with the sections in the slice plane of the Popcorn voids of the halo tracers ($n_0=2.5\times10^{-4}\,h^3$Mpc$^{-3}$; blue). (d) Zoom on one of these voids (white square in c): the tracer halos above $1.4\times10^{13}\,h^{-1}M_\odot$ (circles, size $\propto M^{1/3}$), the boundary of the void (solid) and its member spheres (dashed). The color scale is logarithmic in all panels.}
\label{fig:webzoom}
\end{figure*}

To study the origin of the quadrupole, we analyze the simulations with the axes of Sect.~\ref{sec:tidal}: the stretching axis $\hat{\boldsymbol e}_{\min}$, the axis of most compression $\hat{\boldsymbol e}_{\max}$, and the shape axes $\hat{\boldsymbol e}_1$--$\hat{\boldsymbol e}_3$. In the AbacusSummit box at $z=0.2$ we compute the three-dimensional tidal tensor of halo tracers with $n_0=2.5\times10^{-4}\,h^3$Mpc$^{-3}$, smoothed with a Gaussian of $20\hmpc$, at the centers of 4\,468 Sparkling voids with $15\le\Reff<40\hmpc$, and the unit vector $\hat{\boldsymbol u}$ from each void center to every halo of mass $M>M_{\rm cl}$ at distances between $\Reff$ and $3\Reff$. For isotropic directions $\langle|\hat{\boldsymbol u}\cdot\hat{\boldsymbol e}|\rangle=1/2$ for any axis $\hat{\boldsymbol e}$. Along the axis of least compression, $\hat{\boldsymbol e}_{\min}$, we find $\langle|\hat{\boldsymbol u}\cdot\hat{\boldsymbol e}_{\min}|\rangle=0.578\pm0.001$, $0.597\pm0.002$ and $0.642\pm0.006$ for $M_{\rm cl}=10^{14}$, $2\times10^{14}$ and $5\times10^{14}\,h^{-1}M_\odot$ (117\,702, 29\,529 and 2\,596 pairs; bootstrap errors over voids), and along the axis of most compression, $\hat{\boldsymbol e}_{\max}$, 0.420, 0.401 and 0.369. \textbf{The clusters around a void sit at the ends of its axis of least compression, and more so the more massive they are} (Fig.~\ref{fig:clusterzoom}). Of the halos above $5\times10^{14}\,h^{-1}M_\odot$, 30\% lie within $30^\circ$ of $\hat{\boldsymbol e}_{\min}$, against 13\% for isotropic directions. These are the concentrations of mass that produce the positive quadrupole of the convergence along the axis. Table~\ref{tab:align} collects these alignments, and Fig.~\ref{fig:webzoom} shows the simulation in which they are measured.

\begin{table}
\caption{Alignments with the tidal axes around AbacusSummit voids. Top: mean $|\cos|$ of the angle between the direction from the void center to each halo with $M>M_{\rm cl}$ at $\Reff<r<3\Reff$ and the axes of least ($\hat{\boldsymbol e}_{\min}$) and most ($\hat{\boldsymbol e}_{\max}$) compression, at $z=0.2$, and the fraction of pairs within $30^\circ$ of $\hat{\boldsymbol e}_{\min}$. Bottom: mean $|\hat{\boldsymbol e}_1\cdot\hat{\boldsymbol e}_{\min}|$ of the major axis of Popcorn void volumes, for the halo tracers, Poisson catalogs of the same density, and the halo tracers with shuffled tidal tensors. Isotropic directions give 0.5 and 13\%.}
\label{tab:align}
\centering\footnotesize\setlength{\tabcolsep}{2pt}
\begin{tabular}{lcccc}
\toprule
$M_{\rm cl}$ [$h^{-1}M_\odot$] & $N_{\rm pairs}$ & $\hat{\boldsymbol e}_{\min}$ & $\hat{\boldsymbol e}_{\max}$ & $<30^\circ$ \\
\midrule
$10^{14}$ & 117\,702 & $0.578\pm0.001$ & $0.420\pm0.001$ & 21\% \\
$2\times10^{14}$ & 29\,529 & $0.597\pm0.002$ & $0.401\pm0.002$ & 24\% \\
$5\times10^{14}$ & 2\,596 & $0.642\pm0.006$ & $0.369\pm0.005$ & 30\% \\
\midrule
Void major axis & $N_{\rm v}$ & Halos & Poisson & Shuffled \\
\midrule
$z=0.2$ & 310 & $0.329\pm0.015$ & $0.397\pm0.009$ & $0.500\pm0.016$ \\
$z=1.4$ & 315 & $0.337\pm0.015$ & 0.366 & $0.502\pm0.017$ \\
\bottomrule
\end{tabular}
\end{table}

\begin{figure*}[t]
\centering
\includegraphics[width=0.72\textwidth]{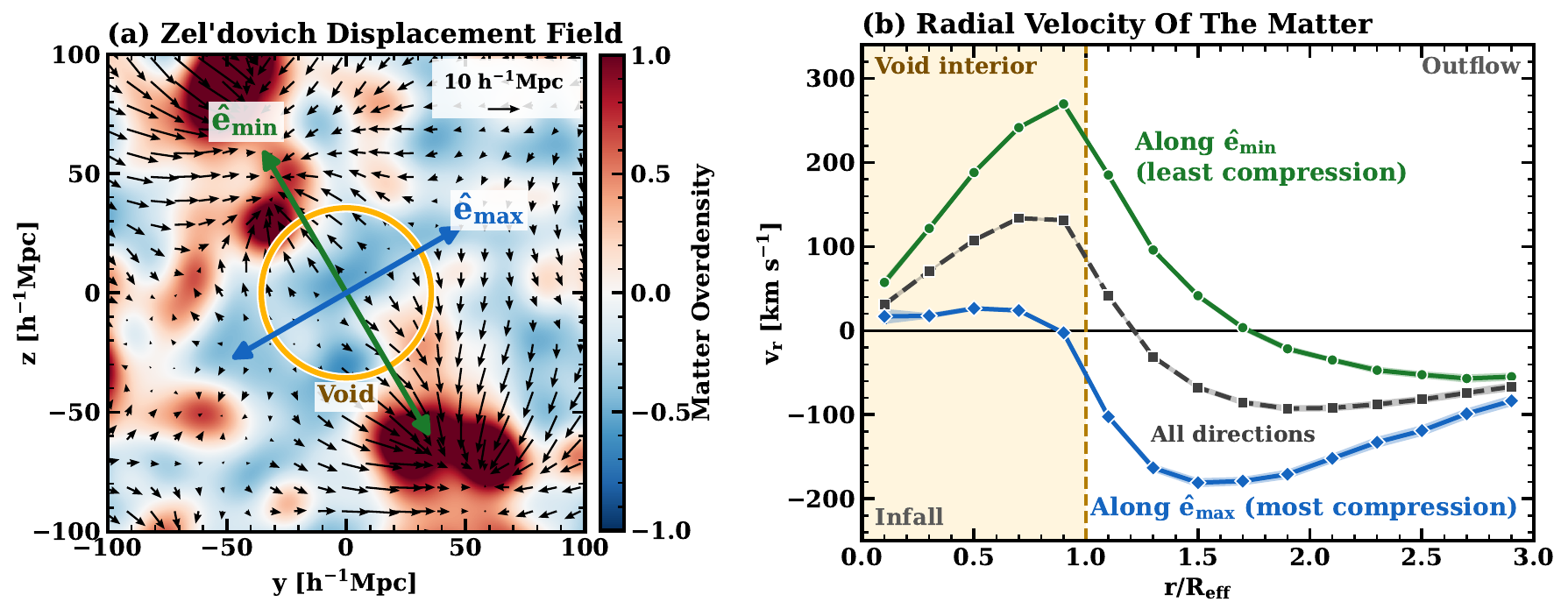}
\caption{Displacement and flow of the matter around the Sparkling voids of the AbacusSummit halo tracers at $z=0.2$. (a) Zel'dovich displacement $D\boldsymbol\Psi_0$ [Eq.~(\ref{eq:zel})] around one void of $\Reff=35.6\hmpc$ (circle), from the matter smoothed with a Gaussian of $8\hmpc$ (color), in a slice of $15\hmpc$ and relative to the mean inside the circle, with the axes of least (green) and most (blue) compression. (b) Radial velocity relative to the mean velocity inside $\Reff$, averaged over 4\,468 voids (median radius $20.1\hmpc$) in cones of half-opening $30^\circ$ around the two axes and in all directions; bands: jackknife errors.}
\label{fig:flows}
\end{figure*}

We have also analyzed the velocity field. With the particles of the same box, we measure the radial velocity of the matter around the same voids, relative to the mean velocity inside $\Reff$, in cones of half-opening $30^\circ$. We find that along $\hat{\boldsymbol e}_{\min}$ the matter flows out of the void at up to $270\,\kms$ at $0.9\Reff$, and the wall is still expanding at $185\,\kms$ at $1.1\Reff$; along $\hat{\boldsymbol e}_{\max}$ the interior is almost at rest ($|v_r|<30\,\kms$) and the wall falls in at 100--$180\,\kms$ between 1.1 and $1.9\Reff$. The density of the wall at 1.1--$1.5\Reff$ is 1.40--1.44 times the mean along $\hat{\boldsymbol e}_{\min}$ and 0.97--1.16 along $\hat{\boldsymbol e}_{\max}$. \textbf{The expansion of a void is anisotropic and set by its tidal field} (Fig.~\ref{fig:flows}). Averaged over all directions, the velocity and density profiles have the familiar shape of an expanding void with a compensating wall; the split by the tidal axis shows that the outflow, the wall and its mass excess are concentrated along $\hat{\boldsymbol e}_{\min}$, which is where the oriented quadrupole of the convergence is positive.

The shapes of the voids are also related to the tidal field. For the voids of a finder that builds each void from overlapping spheres \citep[Popcorn;][paper~I]{Richarte2026}, applied to the same tracers, the major axis $\hat{\boldsymbol e}_1$ of the inertia tensor of the void volume gives $\langle|\hat{\boldsymbol e}_1\cdot\hat{\boldsymbol e}_{\min}|\rangle=0.329\pm0.015$ at $z=0.2$ (310 voids) and $0.337\pm0.015$ at $z=1.4$ (315 voids), against $0.500\pm0.016$ when the tidal tensors are shuffled among the voids, and 0.397 and 0.366 for the voids of Poisson catalogs of the same density, which measure the part of the alignment produced by the void deficit itself. \textbf{The major axis of a void lies across the axis of least compression}: the void is short where its walls are closest and its outflow fastest, so that it becomes rounder as it expands, as for an isolated ellipsoidal underdensity \citep{Icke1984}. The voids of the halos exceed the Poisson alignment by $0.068\pm0.018$ at $z=0.2$, a $3.8\sigma$ excess produced by the surrounding structure.

\section{Discussion}\label{sec:discussion}

\emph{The large-scale distribution of dark matter.} In our work, we have studied the oriented lensing quadrupole tracing the mass distribution around cosmic voids. This measure includes the mass associated with halo tracers as well as that in other halo mass ranges, or in a smoother distribution. A $\Lambda$CDM BOSS template built from the tracer halo masses alone has the same radial profile as the template of all the mass with approximately half its amplitude (a factor of 1.95). When fitted to the data, it gives $A_{\kappa_2}=1.57\pm0.37$ instead of 0.81. We argue that the difference comes from the mass outside dark matter halos, which is expected to be biased with respect to that of halos. In the particles of the box at $z=0.2$, which separate the particles in halos from the others, the fraction of the mass in halos is 42\% on average, but it falls to 30\% at $r<0.5\Reff$ inside the voids and rises to 47\% in their walls at $r\simeq1.1\Reff$. Integrated over $r<\Reff$, the deficit of all the matter is 1.4 times that of the mass in halos, and in the walls at $1<r/\Reff<1.5$ the excess is 1.7 times larger. \textbf{Only a template with all the mass, in tracer halos and elsewhere, is able to reproduce the amplitude of the oriented quadrupole}. Thus, as expected, the CMB lensing of oriented voids also includes the diffuse matter of the walls and filaments, which galaxy surveys do not trace directly.

\emph{Amplitudes relative to $\Lambda$CDM.} 
Both samples give amplitudes slightly below unity, $0.81\pm0.19$ for BOSS and $0.79\pm0.14$ for the quasars, consistent with $\Lambda$CDM at $1.0\sigma$ and $1.5\sigma$. For BOSS, we measure the tidal field of the template using the halos that define the voids, at half the density of the full BOSS sample used in the data, so the mock voids may be oriented less precisely, and the template may be slightly diluted relative to the data. This template is in real space. For the quasars, the tidal tracers of the template have the density of the DR1 ELGs and quasars, and the template includes the redshift-space distortions and the redshift errors of the data; with a template in real space, the PR4 amplitude is lower, $0.66\pm0.14$ instead of $0.76\pm0.17$. The template uncertainty from sample variance, measured with three phases of the simulation, is 0.11 for BOSS, about 14\%. With the present errors, the measurements do not separate these effects. The monopoles of the same quasar voids agree with paper~I; the PR4 and ACT values, $0.50\pm0.13$ and $0.96\pm0.18$, differ by $2\sigma$, which is within the scatter expected for the partly independent sets of voids covered by the two maps.

\emph{Relation to previous work.} The alignment of void shapes with the tidal field of the surrounding structure was found in simulations by \citet{Platen2008}, and the anisotropic expansion of voids has been described in terms of the tidal field since \citet{Icke1984} and \citet{Sheth2004}. In our simulations we find that the outflow is fastest along the axis of least compression, and that the void is shortest in that direction, in agreement with these works. In the data, oriented stacking had been used for the thermal Sunyaev--Zel'dovich signal of clusters \citep{Lokken2022} and for the CMB lensing of galaxies \citep{LeeHadzhiyska2026}. The measurements presented here extend it to cosmic voids, where we detect the anisotropy of the surrounding mass distribution at $3.8\sigma$ and $5.6\sigma$ levels in two independent samples, and reach as far as $z=2$ with the quasars, close to the CMB lensing kernel maximum.

\emph{From $z=0.4$ to $z=1.5$.} The two samples are very different. The BOSS voids have a median radius of $19.6\hmpc$ at a median redshift of about 0.45, and their tidal field is traced by galaxies with $n\simeq3\times10^{-4}\,h^3$Mpc$^{-3}$; the quasar voids are twice as large, lying at $z\simeq1.5$, and have an associated tidal field traced by the DESI ELGs and quasars samples, whose density falls steeply above $z\simeq1.6$ and with completeness varying across the footprint. Nevertheless, the amplitudes are remarkably similar, and in both samples the quadrupole rises with distance from the void center, reaching a peak in the walls at 1.5--$2.5\,\theta_v$ (Table~\ref{tab:rings}). Within the $\Lambda$CDM scenario, the linear tidal field grows as $D(z)$ and the anisotropic outflow of Eq.~(\ref{eq:vzel}) as $fD$, so that the wall anisotropy is expected to be weaker at higher redshift for voids at a fixed comoving size. The adopted templates include this evolution and therefore, the agreement of both amplitudes ($\sim 1$) shows that the anisotropic environment of voids grows as predicted by  $\Lambda$CDM over this range. Relative to the monopole, the quasar quadrupole is somewhat larger than that of BOSS: in the outer rings $\kappa_2\simeq3\times10^{-4}$, against a wall monopole of $2.4\times10^{-4}$, while for BOSS the two are $2.0\times10^{-4}$ and $2.6\times10^{-4}$. The quasar template has the same feature, with $\kappa_2$ reaching 0.87 times the peak of $\kappa_0$, so the larger ratio is expected in $\Lambda$CDM for these larger voids.

\emph{Prospects.} The quasar measurements are limited by the number of cosmic voids and by the noise intrinsic to the lensing maps. Since the significance grows as the square root of the number of voids, the DESI DR2 quasars, with about twice the area of DR1 and a more uniform completeness, should give the oriented quadrupole at about $8\sigma$ with the present maps. We also stress that with these data, the oriented quadrupole may be measured in several bins of redshift from $z=0.15$ to $z=2$. The amplitude relative to the monopole depends on the rate at which the tidal field drains the voids, so its evolution could provide a test of the growth of anisotropic structure around underdense regions.

\section{Summary and conclusions}\label{sec:conclusions}

We have performed a statistical analysis of the Planck PR4 and ACT DR6 lensing convergence around Sparkling voids oriented by the projected tidal field of the surrounding galaxies, in BOSS DR12 at $0.15<z<0.60$ and in DESI DR1 quasars at $1<z<2$. We have compared the convergence profiles with $\Lambda$CDM templates built in the same way from the AbacusSummit light cones. We can summarize our main results as follows.

\begin{itemize}
\item For 9\,826 BOSS voids we find the PR4 quadrupole at $3.8\sigma$. Its amplitude relative to the template is $A=0.81\pm0.19$, a $4.3\sigma$ detection consistent with $\Lambda$CDM, and $0.75\pm0.18$ with ACT. The template uncertainty from sample variance is 0.11.

\item For 10\,384 DESI DR1 quasar voids we find the quadrupole at $4.9\sigma$ with PR4, and PR4 and ACT together give $A=0.79\pm0.14$, a $5.6\sigma$ detection at $1<z<2$. The tidal field of the DESI tracers is measured relative to the DR1 random catalogs, correcting for the survey angular completeness.

\item We find that in both samples the signal originates in the walls at 1.5--2.5 void radii, the $45^\circ$ component is null, and no stack with shuffled orientations reaches the measured signal. It is present in both Galactic caps, at all radii and redshifts, and is twice as large around quasar voids with the strongest tides.

\item Popcorn voids stacked along their own major axis give, in the simulations, at most half of the wall quadrupole obtained along the tidal axis, and a negative quadrupole in their interior. Thus we conclude that the anisotropy originates mainly from the tidal field and is not strongly related to the void interior shape.

\item In the simulations we find that the most massive clusters surround voids at the ends of their axes of least compression, the mass outflows up to $270\,\kms$.
\end{itemize}

We conclude that the mass around voids is organized along the tidal field of the galaxies from $z=0.15$ to $z=2$ with an amplitude consistent with the $\Lambda$CDM predictions. DESI DR2 samples, with more uniform completeness and twice the area, will sharpen the determination of void orientations at $z>1$. We notice that the stacking procedure contains only the signal in projection on the plane of the sky, although the higher resolution of ACT, SPT-3G and the Simons Observatory will enable us to resolve the quadrupole inside the voids and its redshift evolution.
The Aletheia simulations \citep{Sanchez2026}, with snapshots from $z=3$ to $z=0$ and several cosmologies, can give a three-dimensional description of the voids and their orientation with respect to the global tidal field as well as the time evolution.
We argue that the comparison of these measures combined with observed lensing convergence estimates can give useful restrictions to current cosmological models.

\section*{Data availability}
All the data used in this work are public: the BOSS DR12 large-scale structure catalogs (\url{https://data.sdss.org/sas/dr12/boss/lss/}), the DESI DR1 clustering catalogs and randoms (\url{https://data.desi.lbl.gov/public/dr1/survey/catalogs/dr1/LSS/iron/LSScats/v1.5/}), the Planck PR4 (\url{https://github.com/carronj/planck_PR4_lensing}) and ACT DR6 (\url{https://lambda.gsfc.nasa.gov/product/act/}) lensing maps, and the AbacusSummit and AbacusLensing products (\url{https://data.desi.lbl.gov/public/cosmosim/}). The BOSS Sparkling void catalog and the tidal position angles of the BOSS and quasar voids are available upon reasonable request.

\begin{acknowledgements}
M.G.R. is partially supported by UFABC (Brazil) and WFSA. This work was partially supported by the Consejo Nacional de Investigaciones Cient\'ificas y T\'ecnicas (CONICET, Argentina) and the Secretar\'ia de Ciencia y Tecnolog\'ia de la Universidad Nacional de C\'ordoba (SeCyT-UNC, Argentina). This research uses data from the Sloan Digital Sky Survey (BOSS DR12), the Dark Energy Spectroscopic Instrument (DESI) Data Release 1, Planck (ESA), and the Atacama Cosmology Telescope, as well as the AbacusSummit simulations.
\end{acknowledgements}

\begin{appendix}
\nolinenumbers

\section{Templates}\label{app:templates}

\emph{BOSS.} The AbacusSummit halo light cone of the base simulation stores, for each CompaSO halo that crosses the past light cone of an observer at $(-990,-990,-990)\hmpc$, its interpolated position, redshift and mass, in 12 files that cover one octant to $z=0.763$ ($5\,157$\,deg$^2$). In each redshift slice $[z_k,z_k+0.0125)$ we keep the $N_k$ most massive halos,
\begin{equation}\label{eq:Nk}
N_k={\rm round}\!\left[n_0\,\frac{\pi}{6}\left(\chi^3(z_k+0.0125)-\chi^3(z_k)\right)\right],
\end{equation}
with $n_0=1.5\times10^{-4}\,h^3$Mpc$^{-3}$, place them in the box with a Poisson buffer outside the octant, and run the same finder and tidal orientation as in the data. The mock contains 5\,723 voids with a median radius of $20.0\hmpc$, against $19.8\hmpc$ in BOSS. For the convergence, we use the Born maps of all the particles of the same light cone \citep{Hadzhiyska2023}. The public map for a source at $z=1089$ is complete only on 4.4\% of the sky, but the maps for sources at redshift $z_s\le0.8$ cover the whole octant. With $\kappa(\chi_s)$ the Born convergence map for sources at comoving distance $\chi_s$ and $F(\chi_s)=\chi_s\kappa(\chi_s)$, the CMB convergence of the matter at $\chi<\chi_m$ is
\begin{equation}\label{eq:bornpart}
\kappa_{<\chi_m}=F'(\chi_m)\left(1-\frac{\chi_m}{\chi_*}\right)+\frac{F(\chi_m)}{\chi_*},
\end{equation}
where $\chi_*$ is the distance to $z=1089$ and $F'=dF/d\chi_s$ is the difference of $F$ for $z_s=0.75$ and 0.80 divided by the difference of their distances; we take $\chi_m=\chi(0.8)$. The map is filtered with the PR4 (or ACT) filter and stacked with the estimators, weights and 50 random realizations of the data. A template built from the halo masses alone has the same radial shape with half the amplitude, because the halos hold only 31\% of the matter of the light cone and the matter outside halos is more strongly depleted inside voids and more strongly concentrated in their walls. The templates of two other phases of the simulation, ph001 and ph002, built from their light-cone halos and convergence planes, give $A_{\kappa_2}=0.82\pm0.20$ and $0.62\pm0.15$ for BOSS, against 0.81 for ph000.

\emph{Quasars.} In the light cone of ph000, over the 4.0\% of the sky where it reaches $z=2$ and the CMB convergence is complete, we select the most massive halos in slices of $\Delta z=0.0125$ to match the DR1 $n(z)$ of the quasars, for the void tracers, and of the ELGs plus quasars, for the tidal tracers, with redshift-space positions and a Gaussian redshift error of $150\,\kms$. The same finder ($R\ge24\hmpc$) gives 3\,143 oriented voids with a median radius of $39\hmpc$, against $40.5\hmpc$ in the data, and we stack the full Born CMB convergence of the simulation. In the template, $\kappa_2$ reaches 0.87 times the peak of $\kappa_0$. A template in real space gives $A_{\kappa_2}=0.66\pm0.14$ (PR4) and $0.53\pm0.18$ (ACT), within $0.6\sigma$ of the baseline.

\section{Null tests}\label{app:nulls}

\emph{Shuffled orientations.} We rotate the axis of every void by an independent random angle $\gamma_i$, which for the per-void sums of Eq.~(\ref{eq:S}) is a rotation of $(S^{(2)}_{ik},S^{(\bar2)}_{ik})$ by $2\gamma_i$, and recompute $\chi^2_{\rm null}(\kappa_2)$ for 100 sets of angles with the same weights, realizations and covariance. For BOSS the shuffled stacks give a median of 8.2, and none reaches the measured 24.2; for the quasars a median of 8.1 and a 95th percentile of 16.8, against 34.4 with PR4, and 8.5 and 14.6 against 16.8 with ACT. The shuffled stacks share the weights, footprint, and covariance of the measurement, so the tail of their distribution is the false-detection rate of the oriented stack.

\emph{Completeness of DR1.} When the projected overdensity of the DESI tracers is computed with the completeness map, Eq.~(\ref{eq:delta}), instead of the randoms, the quasar quadrupole is null ($\chi^2=3.6$ for 10 rings, shuffled $p=0.96$, $A_{\kappa_2}=0.06\pm0.13$). The position angles of the two estimates, which differ by $\Delta\psi$ for each void, give $\langle\cos2\Delta\psi\rangle=0.54$, so the angular pattern of the DR1 passes, which the clustering weights do not remove, dominates the tidal field of the sparse high-redshift tracers. The randoms carry this pattern and remove it, and the light-cone template, free of it, predicts the amplitude measured with them.

\section{Shapes, tides and orientation}\label{app:theory}
\begin{table*}[t]
\caption{Amplitude of the oriented quadrupole in quartiles of the tidal anisotropy $a_{\rm tid}$.}
\label{tab:quartiles}
\centering
\begin{tabular}{lrcccrccc}
\toprule
 & \multicolumn{4}{c}{BOSS} & \multicolumn{4}{c}{Quasars} \\
Voids & $N$ & PR4 & Abacus & ACT & $N$ & PR4 & Abacus & ACT \\
\midrule
All & 9826 & $0.81\pm0.19$ & 1.00 & $0.77\pm0.39$ & 10384 & $0.76\pm0.17$ & 1.00 & $0.60\pm0.22$ \\
Q1 (weakest tides) & 2457 & $0.07\pm0.42$ & 0.18 & $-0.53\pm0.78$ & 2596 & $0.31\pm0.28$ & 0.68 & $0.37\pm0.43$ \\
Q2 & 2456 & $0.36\pm0.39$ & 0.95 & $0.55\pm0.73$ & 2596 & $0.76\pm0.34$ & 0.76 & $0.60\pm0.44$ \\
Q3 & 2456 & $2.02\pm0.39$ & 1.21 & $1.52\pm0.76$ & 2596 & $0.91\pm0.33$ & 0.76 & $0.79\pm0.44$ \\
Q4 (strongest tides) & 2457 & $0.88\pm0.42$ & 1.71 & $0.59\pm0.79$ & 2596 & $1.41\pm0.33$ & 1.87 & $0.52\pm0.43$ \\
Without Q1 & 7369 & $1.13\pm0.22$ & 1.29 & $0.99\pm0.45$ & 7788 & $0.96\pm0.20$ & 1.11 & $0.70\pm0.24$ \\
\bottomrule
\end{tabular}
\tablefoot{$N$: number of voids covered by PR4. Abacus: amplitude of the AbacusSummit light-cone voids with the same cut, relative to their full sample, for PR4. ACT: the voids covered by the ACT DR6 map, a quarter of the BOSS voids and 37\% of the quasar voids.}
\end{table*}

We collect here the relations between the shape of a void, its tidal field and the quadrupole of its stacked convergence.

\emph{Shape of a void volume.} For a void of volume $U$, with barycenter $\bar{\boldsymbol x}$, the second-moment tensor of its volume is
\begin{equation}\label{eq:inertia}
I_{ij}=\frac{1}{V_U}\int_U(x_i-\bar x_i)(x_j-\bar x_j)\,d^3x .
\end{equation}
A uniform ellipsoid with semi-axes $a\ge b\ge c$ has eigenvalues $\lambda_i=a_i^2/5$, so we assign to every void the semi-axes $a_i=(5\lambda_i)^{1/2}$ along the eigenvectors $\hat{\boldsymbol e}_1$, $\hat{\boldsymbol e}_2$ and $\hat{\boldsymbol e}_3$, the axis ratios $q=b/a$ and $s=c/a$, and the ellipticity $\epsilon=1-s$. On the sky, with the local basis $(\hat{\boldsymbol e}_E,\hat{\boldsymbol e}_N)$ and the projector $P$ onto it, the projected tensor $I^\perp=PIP^{\rm T}$ has eigenvalues $\lambda^\perp_1\ge\lambda^\perp_2$, the projected axis ratio is $q_\perp=(\lambda^\perp_2/\lambda^\perp_1)^{1/2}$, and the position angle of the projected major axis is measured from north through east. For a prolate void ($b=c$) whose long axis makes an angle $\theta$ with the line of sight,
\begin{equation}\label{eq:qperp}
q_\perp=\frac{b}{\left(a^2\sin^2\theta+b^2\cos^2\theta\right)^{1/2}},
\end{equation}
which goes from 1 for $\theta=0$ to $b/a$ for $\theta=90^\circ$.

\emph{Lensing by an ellipsoidal void.} For a uniform void $\boldsymbol x^{\rm T}M\boldsymbol x\le1$, with $M=\sum_i\hat{\boldsymbol e}_i\hat{\boldsymbol e}_i^{\rm T}/a_i^2$, a ray with direction $\hat{\boldsymbol n}$ and impact vector $\boldsymbol\rho\perp\hat{\boldsymbol n}$ crosses the void over the length
\begin{equation}\label{eq:chord}
\ell(\boldsymbol\rho)=\frac{2}{\mathcal N}\left[(\hat{\boldsymbol n}^{\rm T}M\boldsymbol\rho)^2+\mathcal N\left(1-\boldsymbol\rho^{\rm T}M\boldsymbol\rho\right)\right]^{1/2},\qquad\mathcal N=\hat{\boldsymbol n}^{\rm T}M\hat{\boldsymbol n},
\end{equation}
and $\kappa(\boldsymbol\theta)=W(\chi_v)\,\delta_v\,\ell(\chi_v\boldsymbol\theta)$. The integral of $\ell$ over the impact plane is the volume $V$, so $\int\kappa\,d^2\theta=W(\chi_v)\delta_vV/\chi_v^2$ for any shape and orientation. The central chord is $\ell_0=2\mathcal N^{-1/2}$, and relative to the sphere of equal volume, of radius $\Reff=(abc)^{1/3}$,
\begin{equation}\label{eq:kc}
\frac{\kappa_c}{\kappa_c^{\rm sph}}=\frac{1}{\Reff}\left[\sum_i\frac{(\hat{\boldsymbol n}\cdot\hat{\boldsymbol e}_i)^2}{a_i^2}\right]^{-1/2},
\end{equation}
that is, $a/\Reff$ for a prolate void seen along its long axis and $b/\Reff$ for one seen across it. The isocontours of $\kappa$ are ellipses with the axis ratio $q_\perp$ of Eq.~(\ref{eq:qperp}), which gives the quadrupole of Eq.~(\ref{eq:k2model}).

\begin{figure}
\centering
\includegraphics[width=0.94\columnwidth]{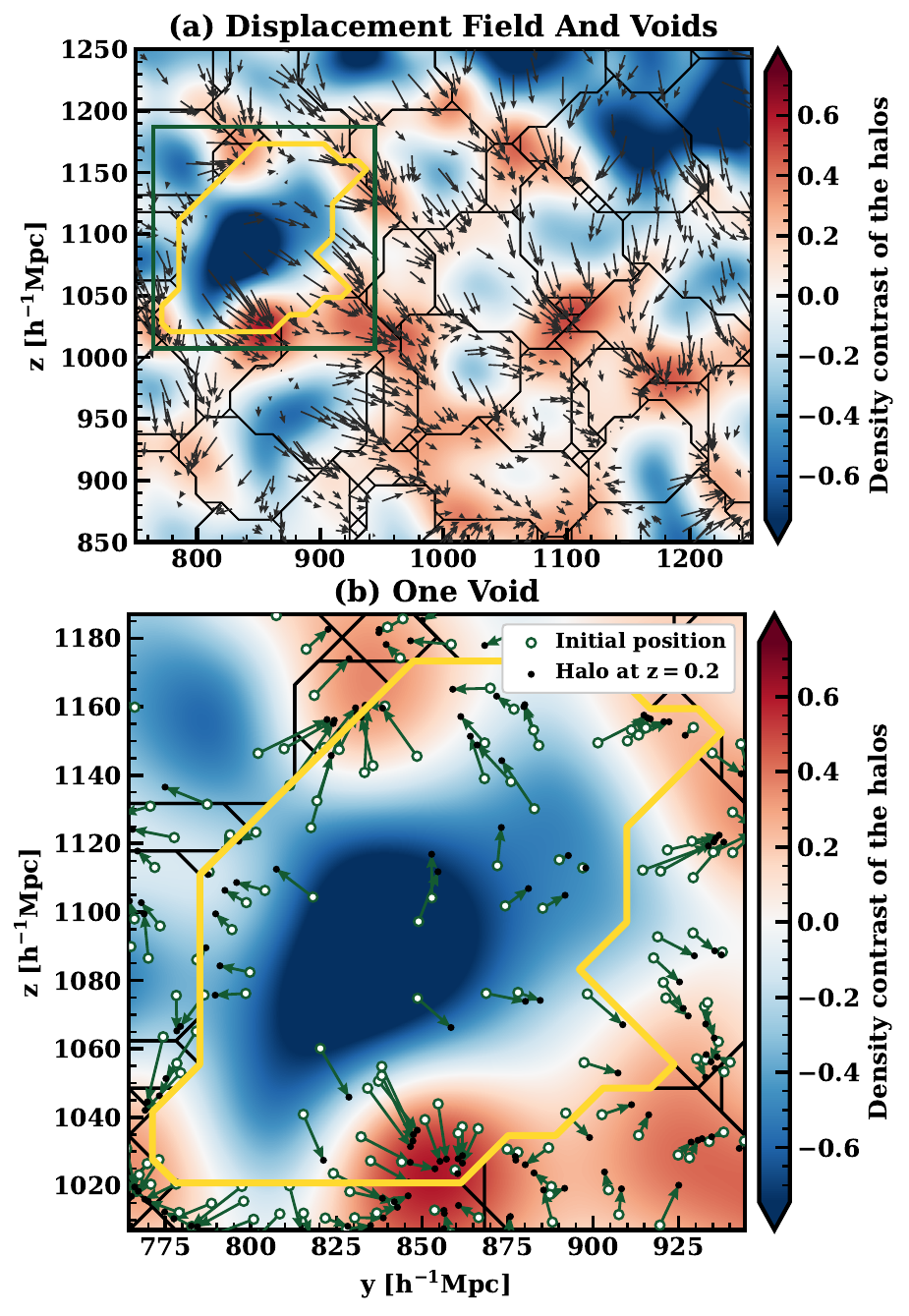}
\caption{Voids in the displacement field of the AbacusSummit halos ($n_0=2.5\times10^{-4}\,h^3$Mpc$^{-3}$, $z=0.2$), reconstructed with BitVF, in a slice of $20\hmpc$. Color: density contrast of the halos, from the divergence of the displacement; lines: boundaries of the voids. (a) Displacement of the halos (arrows) in a region of $500\times400\hmpc$; the green square is the frame of the lower panel. (b) The void with $\Reff=77\hmpc$ around the deepest minimum (yellow line): initial positions (circles), positions at $z=0.2$ (dots) and the displacement between them, relative to the mean displacement of the halos of the void. The halos move from the interior to the walls, and the void is not a sphere: its semi-axes are 117, 79 and $61\hmpc$.}
\label{fig:bitvf}
\end{figure}

\emph{Tidal field of the void and of its environment.} The three-dimensional tidal tensor is $T_{ij}=\partial_i\partial_j\Phi$, with $\nabla^2\Phi=\delta$, and its eigenvalues $\tau_{\min}\le\tau_{\rm int}\le\tau_{\max}$, with eigenvectors $\hat{\boldsymbol e}_{\min}$, $\hat{\boldsymbol e}_{\rm int}$ and $\hat{\boldsymbol e}_{\max}$, define the axes of least and most compression. In the Zel'dovich approximation, the comoving position of a fluid element with Lagrangian position $\boldsymbol q$ is
\begin{equation}\label{eq:zel}
\boldsymbol x(\boldsymbol q,z)=\boldsymbol q+D(z)\,\boldsymbol\Psi_0(\boldsymbol q),\qquad\boldsymbol\Psi_0=-\nabla_q\Phi_0,\qquad\nabla^2_q\Phi_0=\delta_0,
\end{equation}
with $D$ the linear growth factor normalized to $D(0)=1$, $\boldsymbol\Psi_0$ the displacement field and $\delta_0$ the linear density contrast extrapolated to $z=0$. In the frame of the eigenvectors, a small sphere around $\boldsymbol q$ becomes an ellipsoid with axes proportional to $1-D\tau_i$, and the peculiar velocity along each axis, at comoving distance $x_i$ from the center, is
\begin{equation}\label{eq:vzel}
v_i=-\frac{H(z)\,f(z)\,D(z)}{1+z}\,\tau_i\,x_i,
\end{equation}
with $H$ the Hubble rate and $f=d\ln D/d\ln(1+z)^{-1}$ the linear growth rate. Matter therefore streams out fastest along $\hat{\boldsymbol e}_{\min}$, as measured in Fig.~\ref{fig:flows}, and accumulates in the structures at the ends of this axis (Table~\ref{tab:align}).

\emph{Voids in the displacement field.} To linear order, mass conservation gives $\delta\simeq-D\,\nabla_q\cdot\boldsymbol\Psi_0$, so a void is a region where the displacement diverges. With this definition, the BitVF finder \citep{Sartori2026} reconstructs the initial position $\boldsymbol q$ of each tracer at $\boldsymbol x$ by optimal transport, computes the density contrast of the tracers $\delta_{\rm tr}\simeq-\nabla_q\cdot(\boldsymbol x-\boldsymbol q)$, and assigns to each void all the cells whose flow starts at the same minimum of $\delta_{\rm tr}$. No shape is assumed. Figure~\ref{fig:bitvf} shows the result for the AbacusSummit halos. The boundaries follow the walls, where the flows of neighboring voids meet, and the mean ellipticity of the 2\,675 voids is $\langle\epsilon\rangle=0.40$, or $c/a\simeq0.6$. Uniform random points give nearly the same value (0.395), so the mean ellipticity is set mostly by the definition of the voids.

The void contributes its own deficit to the tidal tensor at its center. For a uniform ellipsoid of contrast $\delta_v<0$ the interior potential is $\Phi=\tfrac12\delta_v\sum_i\mathcal A_ix_i^2$, with the shape coefficients
\begin{equation}\label{eq:alpha}
\mathcal A_i=\frac{abc}{2}\int_0^\infty\frac{du}{(a_i^2+u)\,\Delta(u)},\qquad\Delta^2(u)=\prod_{j=1}^3(a_j^2+u),
\end{equation}
where $u$ is an integration variable; they satisfy $\sum_i\mathcal A_i=1$ and $\mathcal A_i=1/3$ for a sphere, so that $T_{ii}=\mathcal A_i\delta_v$ along the axes of the void. The coefficient $\mathcal A_i$ is largest for the shortest axis, so the self-tide of an isolated void is most negative along its minor axis, so that the void expands fastest along it and becomes rounder \citep{Icke1984}, and its major axis lies across $\hat{\boldsymbol e}_{\min}$. For a prolate void with $b/a=c/a=0.6$, $\mathcal A_i=0.21$ along the major axis and 0.40 along the two minor axes, so that the self-tide along the minor axes is 1.9 times stronger. The Poisson voids of Table~\ref{tab:align}, which have no environment, measure this self-alignment ($\langle|\hat{\boldsymbol e}_1\cdot\hat{\boldsymbol e}_{\min}|\rangle=0.397$), and the excess of the halo voids measures the contribution of the surrounding structure.

\emph{Projected tides and the strength of the alignment.} In a redshift shell of width $L_{\rm sh}$, the projected overdensity keeps the Fourier modes with wavenumber along the line of sight $k_\parallel\lesssim1/L_{\rm sh}$, so the projected tidal tensor of Sect.~\ref{sec:tidal} is the transverse block of the three-dimensional tensor averaged over the shell. Its axis of least compression is the projection of $\hat{\boldsymbol e}_{\min}$ when this axis lies close to the plane of the sky, and its anisotropy $a_{\rm tid}$ is small when $\hat{\boldsymbol e}_{\min}$ points along the line of sight. For an axisymmetric field with $\tau_{\rm int}=\tau_{\max}$ and $\hat{\boldsymbol e}_{\min}$ at an angle $\theta$ from the line of sight, the transverse block of $T_{ij}$ has eigenvalues $\tau_{\max}$ and $\tau_{\max}-(\tau_{\max}-\tau_{\min})\sin^2\theta$, so that
\begin{equation}\label{eq:atid}
a_{\rm tid}\propto(\tau_{\max}-\tau_{\min})\,\sin^2\theta ,
\end{equation}
and the measured axis is the projection of $\hat{\boldsymbol e}_{\min}$ on the sky. For isotropic orientations, $\sin^2\theta>1/2$ for 71\% of the voids, so a cut at the median $a_{\rm tid}$ selects voids whose axis of least compression lies preferentially on the sky, where the walls at its ends are seen side by side, and the projected quadrupole is largest. The noise of the measured field also sets the error on the angle. If $Q$ and $U$ carry independent noise of dispersion $\sigma_Q$, the angle of Eq.~(\ref{eq:psi}) has, for $\sigma_Q\ll a_{\rm tid}$, an error
\begin{equation}\label{eq:sigpsi}
\sigma_\psi\simeq\frac{\sigma_Q}{a_{\rm tid}},
\end{equation}
so that voids with weak tides are oriented less precisely. Both effects make the voids with large $a_{\rm tid}$ carry most of the quasar signal (Fig.~\ref{fig:qsosplits}b). If the measured position angle differs from the true one by an error $\delta\psi$, the stacked quadrupole is
\begin{equation}\label{eq:dilution}
\kappa_2^{\rm stack}=\langle\cos2\delta\psi\rangle\,\kappa_2^{\rm true}\simeq e^{-2\sigma_\psi^2}\,\kappa_2^{\rm true},
\end{equation}
where the last step holds for Gaussian errors of dispersion $\sigma_\psi$. Shot noise and a large smoothing both increase $\sigma_\psi$, which explains the decrease of the BOSS signal for $\beta=2$ (Table~\ref{tab:phases}) and the dilution of a template whose tidal tracers are sparser than those of the data. Because the template is processed with the same tracers, density and estimator as the data, the same dilution enters both, and the amplitude $A$ is free of it to first order.

\emph{Quartiles of the tidal anisotropy.} We have also divided both samples into quartiles of $a_{\rm tid}$, and fitted the PR4 quadrupole of each one with the template of the full sample (Table~\ref{tab:quartiles}). The same cuts, at the quartiles of each catalog, are applied to the AbacusSummit voids. In both samples the amplitude increases with $a_{\rm tid}$, as predicted by the simulations, and the quartile with the weakest tides gives no significant signal. The ACT map, which covers fewer voids, gives the same trend with larger errors. When this quartile is removed, the ratio of the amplitude to its error increases from 4.3 to 5.1 for BOSS and from 4.5 to 4.7 for the quasars, since the remaining voids have stronger signal but are fewer. These cuts were defined after the main analysis, and we use them only as a test of the dependence on the tide.

\end{appendix}

\end{document}